\documentclass[twocolumn]{aastex631}

\shorttitle{Redshift Evolution of Fast Radio Burst Host Dispersion Measures}
\shortauthors{Konietzka et al.}

\usepackage{amsmath}
\usepackage{mathrsfs}
\usepackage{multirow}
\usepackage{enumitem}

\usepackage{needspace}
\usepackage{etoolbox}
\makeatletter
\patchcmd{\enddeluxetable}{\null}{}{}{}
\expandafter\patchcmd\csname enddeluxetable*\endcsname{\null}{}{}{}
\makeatother

\preto{\section}{\needspace{4\baselineskip}}
\preto{\subsection}{\needspace{3\baselineskip}}
\preto{\subsubsection}{\needspace{3\baselineskip}}

\usepackage{float}
\usepackage{placeins}

\usepackage{longtable}   
\usepackage{booktabs}    
\usepackage{natbib}      

\newcommand{\tnm}[1]{\textsuperscript{\rm #1}}

\providecommand{\chg}[1]{#1}
\providecommand{\tnm}[1]{\textsuperscript{\rm #1}}
\providecommand{\arecibo}{Arecibo}
\providecommand{\askap}{ASKAP}
\providecommand{\chime}{CHIME}
\providecommand{\dsa}{DSA}
\providecommand{\fast}{FAST}
\providecommand{\meerkat}{MeerKAT}
\providecommand{\parkes}{Parkes}
\providecommand{\vla}{VLA}

\newcommand{\uDM}{\mathrm{pc}\,\mathrm{cm}^{-3}}
\newcommand{\Mpch}{{h^{-1}}\,\mathrm{Mpc}}

\newcommand{\MS}{\,\mathrm{M}_{\odot}}

\begin{document}

\title{Evidence for the Redshift Evolution of Fast Radio Burst Host Dispersion Measures from Hydrodynamical Simulations and Observations}

\author[0000-0001-8235-2939]{Ralf M. Konietzka}
\altaffiliation{\href{mailto:ralf.konietzka@cfa.harvard.edu}{ralf.konietzka@cfa.harvard.edu}}
\affiliation{Center for Astrophysics $\mid$ Harvard \& Smithsonian, 60 Garden St., Cambridge, MA 02138, USA}

\author[0000-0002-2929-3121]{Daniel J. Eisenstein}
\affiliation{Center for Astrophysics $\mid$ Harvard \& Smithsonian, 60 Garden St., Cambridge, MA 02138, USA}

\author[0000-0002-6648-7136]{Vadim A. Semenov}
\affiliation{Center for Astrophysics $\mid$ Harvard \& Smithsonian, 60 Garden St., Cambridge, MA 02138, USA}

\author[0000-0003-1811-8915]{Oliver Zier}
\affiliation{Center for Astrophysics $\mid$ Harvard \& Smithsonian, 60 Garden St., Cambridge, MA 02138, USA}

\author[0000-0002-7587-6352]{Liam Connor}
\affiliation{Center for Astrophysics $\mid$ Harvard \& Smithsonian, 60 Garden St., Cambridge, MA 02138, USA}

\author[0000-0001-5976-4599]{Volker Springel}
\affiliation{Max-Planck-Institut für Astrophysik, Karl-Schwarzschild-Str. 1, D-85748, Garching, Germany}

\author[0000-0003-2842-9434]{Romeel Dav\'{e}}
\affiliation{Institute for Astronomy, University of Edinburgh, Royal Observatory, Edinburgh, EH9 3HJ, UK}
\affiliation{Department of Physics and Astronomy, University of the Western Cape, Bellville, Cape Town 7535, South Africa}

\author[0000-0001-6950-1629]{Lars Hernquist}
\affiliation{Center for Astrophysics $\mid$ Harvard \& Smithsonian, 60 Garden St., Cambridge, MA 02138, USA}

\begin{abstract}

The host contribution to fast radio burst (FRB) dispersion measures (DMs) is usually treated as a nuisance term that stays constant in the rest frame of each source. 
Here, we examine the FRB host DM evolution across the hydrodynamical simulations TNG, Illustris, and Simba.
Contrary to the common assumption, we find that the host DM evolves strongly with redshift and depends on the baryonic feedback model. 
Both the median and width of the signal follow a broken power law in redshift, exhibiting a single slope below $z \simeq 1$ in all three suites.
This is in tension with a non-evolving rest-frame host DM, which implies an observed signal that decreases with redshift following a power-law slope \mbox{of $-1$}.
We show that stronger feedback produces systematically steeper evolutions and lower amplitudes.
The host DM is dominated by halos with masses of $10^{11}$--$10^{12.5}\,\mathrm{M}_{\odot}$ for FRBs tracing young stellar populations, and $10^{11}$--$10^{14}\,\mathrm{M}_{\odot}$ for FRBs tracing older ones.
The choice of the progenitor population matters little in Illustris and moderately in TNG, while in Simba, tracing older stellar populations produces a much more extended high-DM tail.
We further demonstrate that the star formation rate of the host galaxy provides a good approximation for the host DM.
Using localized FRBs, we constrain the mean host DM evolution, finding a slope $\beta = 0.08 \pm 0.68$ in the observer frame at redshift $0.3$, which corresponds to $1.08$ in the FRB rest frame.
This assumes a fixed cosmic fraction of dispersive electrons, the dominant systematic uncertainty in our study.

\end{abstract}


\section{Introduction}\label{sec:intro}

A large part of the baryons in the Universe resides in diffuse ionized gas that is difficult to detect using conventional observational methods \citep{Fukugita_1998}.
Fast radio bursts (FRBs) have emerged in recent years as a promising tracer to observe these baryons \citep{Macquart_2020, Connor_2025}.
When an FRB signal passes through ionized gas, its interaction with free electrons leads to a frequency-dependent delay in the observed radio pulse \citep{Rybicki_Lightman_1979}.
The resulting dispersion measure (DM) quantifies the column density of free electrons integrated along the line of sight \citep{Ioka_2003}.

Localized FRBs, for which a host has been identified, are of particular interest, since the redshift of the host galaxy provides an independent distance measurement to the source \citep{Cordes_review2019}.
The relationship between extragalactic DM and redshift forms the basis for various applications of FRBs in cosmology \citep{Macquart_2020}.
However, interpreting the observed DM requires the distinction of components from different environments along the line of sight.
While some electrons reside in the Milky Way, the ionized gas in the large-scale structure of the cosmic web leads to another DM contribution. 
Here, we investigate the impact of ionized gas associated with the FRB host, which we denote by $\rm DM_{\rm host}$.

The electron distribution within and around the host halo is closely linked to the baryonic physics of galaxy evolution \citep{FaucherGiguere_2023}.
Gas cools, forms stars, and is redistributed or expelled from galaxies through stellar and AGN-driven feedback.
This alters the amount and spatial distribution of ionized gas and directly affects the electron column density measured by FRBs.

Cosmological hydrodynamical simulations cannot fully resolve the relevant small-scale physics, such that the underlying astrophysical processes, including star formation, stellar winds, black hole growth, and feedback, are described by subgrid models \citep{Vogelsberger_2020}.
Differences in these subgrid prescriptions translate into varying predictions for $\rm DM_{\rm host}$.
Its dependence on uncertain baryonic physics therefore gives $\rm DM_{\rm host}$ a dual role in FRB cosmology.

On the one hand, the host contribution represents one of the key systematic uncertainties for the cosmological use of FRBs \citep{Macquart_2020}.
On the other hand, it is precisely this sensitivity that makes $\rm DM_{\rm host}$ an independent probe of baryonic feedback processes.
If different feedback models transport gas with varying efficiency from the inner regions of galaxies and halos into the circumgalactic medium (CGM) and beyond, they leave characteristic signatures in the distribution of free electrons and with that in the host DMs \citep{Theis_2024_host, Leung_2025_host}.

In an accompanying paper \citep{Konietzka_2026b}, we systematically exploit this complementary sensitivity by jointly investigating host and cosmic contributions as a probe of baryonic feedback.
The present work, however, focuses on the time variation of the gas distribution that leads to the evolution of $\rm DM_{\rm host}$ with redshift.

In recent years, there has been an increasing focus on determining the evolution of $\rm DM_{\rm host}$ in observational data.
\citet{BernalesCortes_2025_host} estimate $\rm DM_{\rm host}$ individually for twelve localized FRBs but find no significant redshift trend.
\citet{Acharya_2025_host} investigate the evolution at the population level and report a weak positive trend, albeit with large uncertainties.
\citet{Sang_2025} and \citet{MasRibas_2026_host}, with over $100$ and $90$ localized FRBs, respectively, also find a positive correlation between $\rm DM_{\rm host}$ and redshift.

Overall, the observations are consistent with a redshift evolution of $\rm DM_{\rm host}$, the strength of which, however, has so far been only weakly determined due to sample size, selection functions, and uncertainties in the cosmic DM contribution.
This is also the reason why most current observational studies that treat the host term as a nuisance parameter do not assume an evolution.

For this reason, it is crucial to utilize hydrodynamical simulations to examine the host term in detail.
Initial approaches to exploring the redshift evolution of host dispersion measures using hydrodynamical simulations, however, have typically been limited to a single simulation suite or a restricted selection of host galaxies, or have used different ways of placing FRBs within them \citep{Jaroszynski_2020_host, Zhang_2020_host, Mo_2023_host, Theis_2024_host, Kovacs_2024_host, Orr_2024_host, Leung_2025_host}.
As a result, a clear and consistent picture of whether, and how strongly, the host contribution evolves across current galaxy formation models has not yet emerged.

In this work, we address these points.
We determine the amplitude and redshift evolution of $\rm DM_{\rm host}$ in the three hydrodynamical simulations, TNG, Illustris, and Simba (Section \ref{sec:sims}), using a unified host definition and analysis pipeline described in Section \ref{sec:methodhost}.
This allows us to distinguish actual differences between galaxy formation models, presented in Sections \ref{subsec:host_ampl} to \ref{subsec:host_shape}, from methodological variations.
We investigate to what extent $\rm DM_{\rm host}$ is linked to the star formation rate of the host galaxy in Section \ref{subsec:host_star_formation_rate}.
We then systematically characterize the redshift evolution of the host DM distributions and examine whether the results of the three simulations can be described by a common parametric model in Section \ref{subsec:host_evolution}.
Finally, we directly compare the predictions obtained in this work with currently available observational data in Section \ref{sec:comp_observations}.
We summarize our findings and present an outlook in Section \ref{sec:conclusions}.

\begin{figure*}[]
    \centering
    \includegraphics[width=0.89\textwidth]{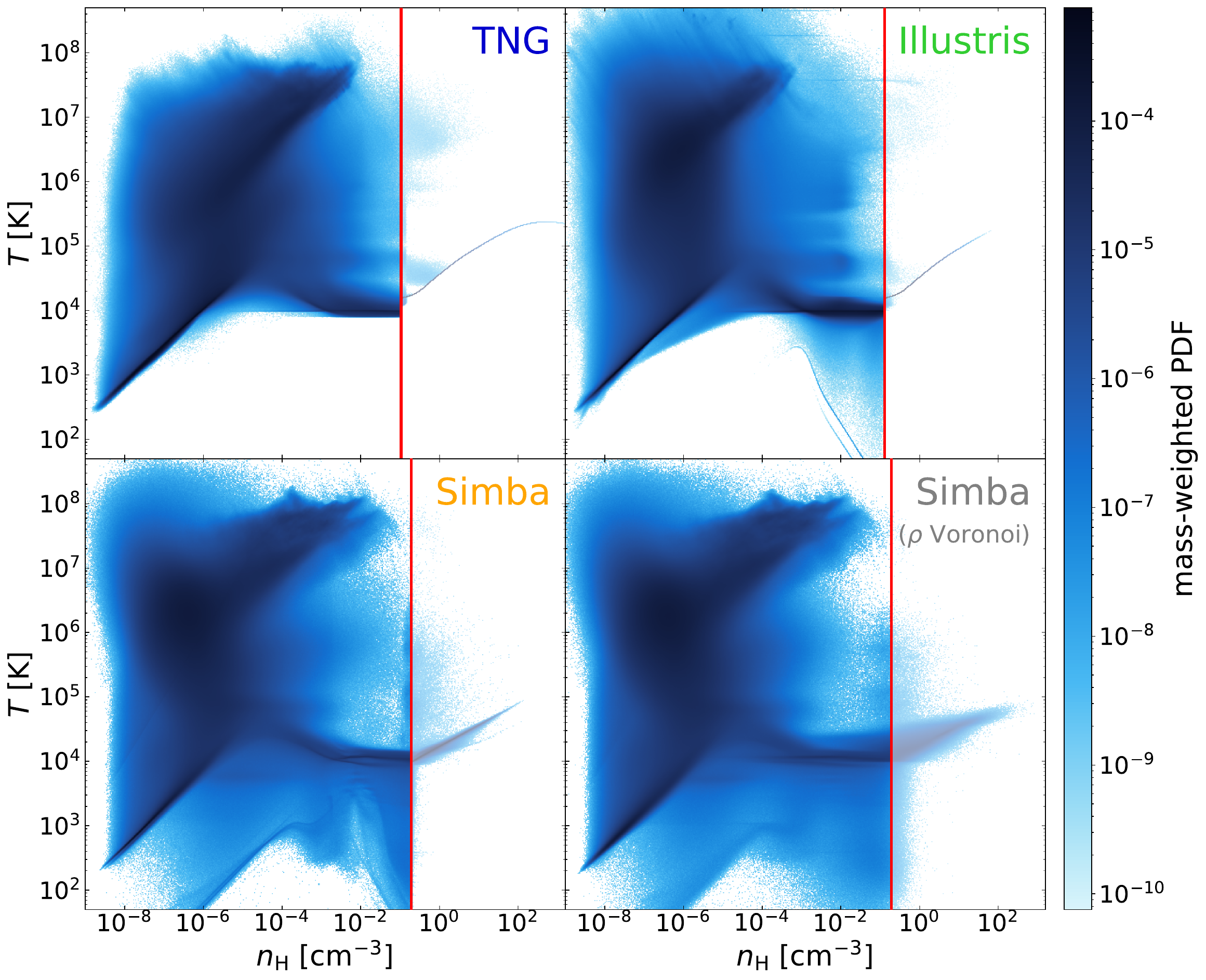}
    \caption{\textbf{Phase diagrams across all simulation suites at $z=0$.}
    We show mass-weighted phase diagrams between the physical hydrogen number density $n_\mathrm{H}$ and temperature $T$ for TNG, Illustris and Simba. 
    In addition, we show the case where we recompute the gas densities on a Voronoi tessellation for Simba.
    The vertical red line marks the star formation threshold of the corresponding simulation, at $n_\mathrm{H} \approx 0.107$ (TNG), $0.13$ (Illustris), and $0.19\,\mathrm{cm^{-3}}$ (both Simba panels).
    We assume the gas which is located to the right of the red line to be predominantly cold (see Section \ref{sec:sims}), such that its electron density is approximately zero. 
    TNG and Illustris display three branches: adiabatically cooling low-density gas, a plateau at $10^4\,\mathrm{K}$, and shock-heated gas reaching $10^8\,\mathrm{K}$.
    The effective equation of state of the star-forming gas appears as a thin line beyond the star formation threshold.
    Simba adds structure that is absent in the two \textsc{Arepo}-based runs.
    The comparison of the two Simba panels isolates the effect of the MFM-based versus the Voronoi density estimator. 
    \label{fig:1_phase_diagrams}}
\end{figure*}

\section{Hydrodynamical Simulations}\label{sec:sims}

In this work we analyze three cosmological hydrodynamical simulations: TNG, Illustris, and Simba.
While all three simulate the coupled evolution of dark matter, gas, stars, and black holes in a cosmological volume, they differ substantially in their underlying subgrid physics and the free parameters governing AGN and stellar feedback.
In the following paragraphs we describe all three simulations in detail and explain how we derive the electron density, the key quantity underlying the dispersion measure, from the numerical outputs.

\subsection{Illustris}\label{sec:illustris}

Illustris \citep{Vogelsberger_2014Nat, Vogelsberger_2014, Genel_2014, Nelson_2015, Sijacki_2015} is a cosmological hydrodynamical simulation run with the moving-mesh code \textsc{Arepo} \citetext{\citealp{Springel_2010_Arepo}; see also \citealp{Pakmor_2016_Arepo, Weinberger_2020_Arepo}}, solving the equations of ideal hydrodynamics on an unstructured Voronoi tessellation.
The simulation adopts a WMAP-9 cosmology \citep{Hinshaw_2013} with $\Omega_\mathrm{m} = 0.2726$, $\Omega_\Lambda = 0.7274$, $\Omega_\mathrm{b} = 0.0456$, and $h = 0.704$.
In this work we use the flagship Illustris run, with a resolution corresponding to $1820^3$ gas cells and the same number of dark matter particles, embedded in a periodic box with side length $75\,h^{-1}\,\mathrm{Mpc}$.
This corresponds to a dark matter particle mass of $m_\mathrm{DM} = 6.26 \times 10^6\MS$ and an initial gas cell mass of $m_\mathrm{gas} = 1.26 \times 10^6\MS$.

We follow \citet{Konietzka_2025} in how to calculate the electron density from the Illustris output.
Specifically, we obtain the fractional electron number density with respect to the total hydrogen number density, $f_{eH}$, from the field \texttt{ElectronAbundance}, as well as the comoving gas mass density from the field \texttt{Density}.
Together with the hydrogen fraction $x_H = 0.76$ and the proton mass $m_p$, we calculate the free electron density $n_e(z)$ using
\begin{equation}\label{eq:nedef}
n_e(z) = f_{eH}(z)\,x_H\,\rho_{\rm gas}(z)\,m_p^{-1}\,(1+z)^3.
\end{equation}

At gas densities above the star formation threshold, however, Illustris uses a subgrid model based on an effective equation of state to calculate the electron abundance \citep{Springel_Hernquist_2003}.
We set the ionization fraction of all cells with a physical hydrogen number density greater than $0.13\,\mathrm{cm^{-3}}$ equal to zero (see Section \ref{subsec:highdensitycells}).

\subsection{IllustrisTNG}\label{sec:tng}

IllustrisTNG \citep[TNG;][]{Pillepich_2018_TNG, Springel_2018_TNG, Marinacci_2018_TNG, Naiman_2018_TNG,Nelson_2018_TNG,Nelson_2019_TNGrelease} is the successor to Illustris \citep[see also][]{Weinberger_2017_TNGmethods, Pillepich_2018_TNGmethods}.
Like Illustris, it solves the hydrodynamic equations using \textsc{Arepo}, additionally incorporating ideal magnetohydrodynamics \citep{Pakmor_2011_magnetic, Pakmor_2013_magnetic, Pakmor_2014_magnetic}.
TNG adopts a Planck 2015 cosmology \citep{Planck_2016} with $\Omega_\mathrm{m} = 0.3089$, $\Omega_\Lambda = 0.6911$, $\Omega_\mathrm{b} = 0.0486$, and $h = 0.6774$.
In this work we use the TNG100-1 run, which, with $m_\mathrm{DM} = 7.5 \times 10^6\MS$ and $m_\mathrm{gas} = 1.4 \times 10^6\MS$, provides a direct resolution match to the flagship Illustris run.
It uses $1820^3$ gas cells and the same number of dark matter particles, embedded in a periodic box with side length $75\,h^{-1}\,\mathrm{Mpc}$.

The electron density is calculated in the same fashion as for Illustris, except that the star formation threshold, above which we set the ionization fraction to zero, differs.
For TNG we set the electron density of all cells with a physical hydrogen number density greater than $n_{\mathrm{H}} \approx 0.107\,\mathrm{cm^{-3}}$ equal to zero\footnote{Note that \citet{Konietzka_2025} make the selection of electron densities that are set to zero based on the star formation rate (SFR) of the corresponding cell. For TNG and Illustris, imposing a cut based on SFR or density is essentially the same. However, as we will see below, this is not the case for Simba. To be consistent across all three simulations, we use a density-based selection here.}.

\subsection{Simba}\label{sec:simba}

Simba \citep{Dave_2019} is run with the meshless finite-mass (MFM) method of \textsc{Gizmo} \citep{Hopkins_2015}.
Simba adopts a flat $\Lambda$CDM cosmology with $\Omega_\mathrm{m} = 0.3$, $\Omega_\Lambda = 0.7$, $\Omega_\mathrm{b} = 0.048$, $H_0 = 68\,\mathrm{km\,s^{-1}\,Mpc^{-1}}$ \citep{Dave_2019}.
In this work we use the Simba flagship run, which follows $2 \times 1024^3$ gas and dark matter particles in a periodic box of $100\,h^{-1}\,\mathrm{Mpc}$.
The particle masses in Simba are $m_\mathrm{DM} = 9.58 \times 10^{7}\,\MS$ and $m_\mathrm{gas} = 1.82 \times 10^{7}\,\MS$.

The calculation of the electron density in Simba is not straightforward and requires a couple of additional steps that we list here.
As for TNG and Illustris, Simba also outputs an electron abundance field entitled \texttt{ElectronAbundance}.
We find that this field is not normalized consistently across particles.
This becomes particularly apparent when we calculate the mean number of electrons in the simulation.
This number is lower by over $10\%$ when derived directly from the \texttt{ElectronAbundance} compared to when derived using the procedure below.

In this work, we reconstruct the electron abundance from the additionally provided chemistry fields which are based on \textsc{Grackle} \citep{Smith_2017}.
We use five different \textsc{Grackle} outputs: the neutral and singly ionized hydrogen abundances, $g_{\mathrm{HI}}$ and $g_{\mathrm{HII}}$, as well as the neutral, singly ionized, and doubly ionized helium abundances, $g_{\mathrm{HeI}}$, $g_{\mathrm{HeII}}$, $g_{\mathrm{HeIII}}$.
We note that these fields are stored with two different normalizations.
This means that a single field is stored partly as a mass fraction of the total gas, partly as a number per hydrogen atom.
In other words, it often occurs that the hydrogen abundance, for example, is assigned as a mass fraction in one of two neighboring particles and as a number per hydrogen atom in the other.

We use a convention-independent ratio formula to sidestep this.
For hydrogen, we first sum both states, neutral and ionized, before dividing the singly ionized hydrogen density by that sum.
Whatever normalization is recorded by a single cell appears in both the numerator and denominator, such that it divides out and leaves the net number of free electrons per hydrogen nucleus.
The same is done for helium, where we multiply the number of electrons provided per helium nucleus by $f_{\mathrm{HeH}} = (1-x_H)\,(4\,x_H)^{-1}$ to account for the fact that there are fewer helium nuclei than hydrogen nuclei.
The quantity $x_H = 0.76$ again denotes the hydrogen fraction.
The two contributions are then added to give the number of free electrons per hydrogen nucleus:
\begin{equation}
  f_{eH}  = \frac{g_{\mathrm{HII}}}{g_{\mathrm{HI}} + g_{\mathrm{HII}}} + \frac{(g_{\mathrm{HeII}} + 2\,g_{\mathrm{HeIII}})\,f_{\mathrm{HeH}}}{(g_{\mathrm{HeI}} + g_{\mathrm{HeII}} + g_{\mathrm{HeIII}})}.
\end{equation}

In the context of high-density cells, which lie above the star formation threshold, it is important to note that star formation in Simba is built around an $\mathrm{H_2}$-based star formation model.
Gas particles become eligible for star formation once they exceed a hydrogen number density threshold\footnote{\citet{Dave_2019} quote a threshold of $0.13\,\mathrm{cm}^{-3}$. However, the effectively used threshold in the simulation is altered by a factor of $h$, resulting in $0.19\,\mathrm{cm}^{-3}$ (R. Dav\'{e}, private communication).} of $n_\mathrm{H} \approx 0.19\,\mathrm{cm}^{-3}$, at which point they are placed on a pressurized ISM equation of state to enforce a minimum pressure floor that resolves the Jeans mass \citep{Dave_2016}.
For such ISM particles, the $\mathrm{H_2}$ fraction is computed on the fly using the subgrid model of \citet{Krumholz_2011}, which depends on the local gas metallicity and effective gas column density \citep{Dave_2016}.
A subtle but important consequence of this scheme is that gas particles can reside on the ISM equation of state while not forming stars.
This implies that we cannot use the star formation rate for Simba to distinguish between cells that are affected by subgrid modeling and cells that are not.
We therefore treat all gas cells beyond the star formation threshold of $n_\mathrm{H} \approx 0.19\,\mathrm{cm}^{-3}$ as cold cells, i.e., we set their electron density to zero.

The one remaining ingredient required to calculate the electron density of a particle is the gas density.
The densities written out by Simba are based on the kernel estimate of the MFM method, which is systematically higher than a volume-based estimate.
To achieve consistency with the runs performed with \textsc{Arepo}, we compute, for each particle, a density from its gas mass and a volume estimate.
The latter is obtained by constructing a Voronoi mesh from the particle positions, which are used as mesh-generating points.
However, we note that a small number of gas particles share an identical spatial coordinate at the single precision in which Simba stores the coordinate data.
These particles occur in pairs whose members have nearly identical velocities, and we suspect that several pairs are the product of particle splitting.
We merge these particles and remove decoupled wind particles before performing the mesh reconstruction.
The electron density then follows from equation~(\ref{eq:nedef}).
From this point forward we will no longer distinguish between gas particles (Simba) and gas cells (TNG, Illustris), but will refer to the gas field constituents in all three simulations as gas cells.

For each simulation, we show the corresponding phase diagram at redshift $z=0$ in Figure \ref{fig:1_phase_diagrams}.
We mark with a red line the star formation threshold for each simulation suite.
One effect of the recalculation of the local gas densities is that a small number of gas particles will move across the threshold of $0.19\,\mathrm{cm}^{-3}$.
To remain consistent with the previous description, we also set the electron density for these cells equal to zero.

\section{Forward Modeling of the FRB Host DM}\label{sec:methodhost}

In this section we discuss how we obtain FRB host DMs from hydrodynamical simulations.
In general, the dispersion measure~(DM) is a column density of free electrons in which each line element is weighted\footnote{The observed time delay of radio waves, with which the dispersion measure signal is determined, scales as the inverse square of the frequency.
The redshift of the frequency reduces the delay by \mbox{$(1+z)^{-2}$}, and the cosmological time dilation increases it by \mbox{$(1+z)$}, resulting in an additional factor of $(1+z)^{-1}$.} by \mbox{$(1+z)^{-1}$} \citep[see][]{Rybicki_Lightman_1979, Ioka_2003}:
\begin{equation}\label{eq:general_DM}
  \mathrm{DM}(z) = \int \frac{n_e}{1+z}\, dl = \int n_{e,c}\,(1+z)\,d\chi,
\end{equation}
where $n_e$ is the physical and $n_{e,c}$ the comoving electron density. We denote the proper distance with $l$, and the comoving distance with $\chi$.

\subsection{Ray-Tracing Through Simulations}\label{subsec:raytracing}

To solve the integral in equation~(\ref{eq:general_DM}) we leverage the forward-modeling framework presented in \citet{Konietzka_2025}.
The framework explicitly determines the path of each ray through the simulation by reconstructing its intersections with individual Voronoi cells.
This way of measuring FRB DMs across cosmological simulations allows us to have percent-level control of uncertainties introduced in the construction of DM mock catalogs \citep[see][for details]{Konietzka_2025}.

Implementing this approach is straightforward for TNG and Illustris, which were run on a Voronoi mesh with \textsc{Arepo}.
The output in Simba, in contrast, does not directly correspond to a density field mapped onto a Voronoi mesh.
As we explained earlier, however, we reconstruct for each Simba snapshot a complete Voronoi grid, such that all three simulations use the same volume-based density estimator and the ray-tracing can be performed in the same fashion.

\subsection{FRB Progenitor Locations}\label{subsec:startpositions}

We select the starting positions of our rays according to two possible FRB formation channels, one arising from a young stellar population and the other from an old one.
This reflects the current uncertainty regarding the nature of FRB progenitors.
Magnetars are strong candidates, as supported by the association of an FRB with a known magnetar \citep{Bochenek_2020_magnetar, CHIME1935}.
Another possible formation channel involves older stellar populations, observationally supported by radio events originating from a globular cluster \citep{Kirsten_2022_globcluster}.
Prompt formation channels, such as magnetars born in core-collapse supernovae, are expected to approximately trace the star formation rate, whereas the stellar mass serves as a proxy for progenitors associated with delayed formation channels, such as compact-object mergers.
The two scenarios thus provide approximate limiting cases for the spatial distribution of FRB progenitors, with intermediate scenarios arising from a mixture of the two.

\begin{figure}[]
    \centering
    \includegraphics[width=\columnwidth]{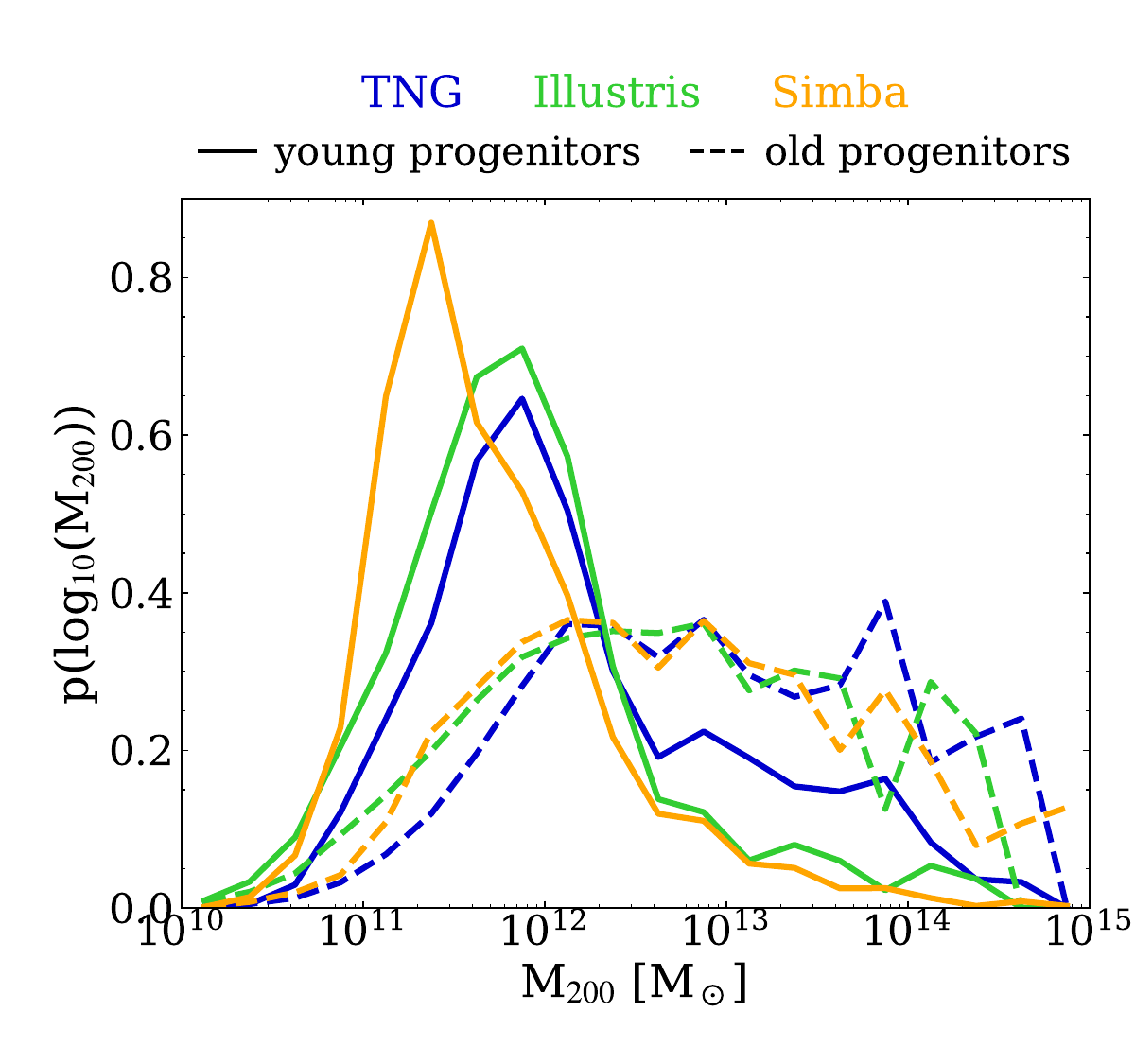}
    \caption{\textbf{Young and old FRB progenitors probe different halo masses.}
    We show the distribution of the total mass of the host halos at $z=0$ for TNG in blue, Illustris in green and Simba in orange.
    The line styles denote the progenitor population, solid for young progenitors and dashed for old progenitors.
    Young progenitors mainly reside in halos with masses between $10^{11}$ and $10^{12.5}\,\MS$.
    Old progenitors are spread over a wider range, mainly from $10^{11}$ to $10^{14}\,\MS$, with a tail extending up to $10^{15}\,\MS$.
    \label{fig:2_host_dist_PDF}}
\end{figure}

To model these two scenarios, we trace the young progenitor population using the star formation rate of gas cells and the old population using the masses of stellar particles.
Specifically, for each simulation, we construct probability density functions (PDFs) from the star formation rates of all gas cells and the masses of all stellar particles, respectively.
For each progenitor type and each simulation, we then make $10^6$ draws from these PDFs to obtain our set of starting locations.
These two weighting schemes preferentially select different halo populations.
The first corresponds to halos hosting galaxies with high star formation rates, with typical halo masses between $10^{11}$ and $10^{12.5} \MS$.
The second favors halos between $10^{11}$ and $10^{14}\MS$, with a tail extending to $10^{15}\MS$.
We show the distribution of our progenitor halos as a function of total halo mass in Figure~\ref{fig:2_host_dist_PDF}.

\subsection{Definition of the Host DM}\label{subsec:defhostDM}

When calculating the host DM, we allow the radio signal to travel along a random direction on the 3D sphere until it reaches an integration depth of $\chi_{\rm max}$. 
The choice of $\chi_{\rm max}$ has to be made with care and depends on how one defines the total FRB host contribution.

In previous simulation-based works, the definition of $\chi_{\rm max}$ differs substantially.
Some studies stop the integration along the line of sight at the edge of the galaxy, or even just of the galactic disk, in which the FRB originated.
As the defining quantity for $\chi_{\rm max}$, \citet{Kovacs_2024_host} use the radius that encloses $99\%$ of the star-forming gas of the host galaxy, 
\citet{Zhang_2020_host} apply the galaxy boundary defined by the subhalo finder algorithm of the simulation, and \citet{Orr_2024_host} use gas within $\pm 20\,\mathrm{kpc}$ of the midplane of the host galaxy.

In contrast, other works integrate further out to also account for the free electrons in the halo of the FRB's birth environment.
\citet{Leung_2025_host} extend their integration to the boundary of the simulation box.
\citet{Mo_2023_host} set $\chi_{\rm max}$ equal to one and \citet{Theis_2024_host} to three virial radii of the parent halo.

In this work, we use an approach that aims to best match the observed host DM quantity.
To this end, we write the DM, defined by equation (\ref{eq:general_DM}), accumulated between comoving distances $\chi_1$ and $\chi_2$ as $\mathrm{DM}(\chi_1,\chi_2)$.
We denote the observed dispersion measure\footnote{The observed dispersion measure also includes contributions from the Milky Way's Galactic halo and star-forming disk \citep{Cordes_2002, Cordes_2003, Konietzka_2024}. As these contributions are not relevant to the discussion in this section, we omit them for simplicity.} of a sightline that starts directly at an FRB position as $\mathrm{DM}_{\rm obs}$, and of a sightline that starts at a random position in the cosmic web as $\mathrm{DM}_{\rm rand}$.
In our coordinate system, the FRB is located at $\chi=0$ and the observer at $\chi_{\rm obs}$.

In this notation, we define the host contribution $\mathrm{DM}_{\rm host}$ as the random variable that, when added independently to the DM of a random sightline, reproduces the distribution of FRB-anchored sightlines,
\begin{equation}\label{eq:host_def}
  \mathrm{DM}_{\rm obs}(0,\chi_{\rm obs}) := \mathrm{DM}_{\rm host} + \mathrm{DM}_{\rm rand}(0,\chi_{\rm obs}).
\end{equation}
By construction, $\mathrm{DM}_{\rm host}$ contains every contribution that is correlated with the host: the electrons from the host galaxy, the parent halo, and the likely overdense cosmic web environment around the host halo.

In hydrodynamical simulations we can measure both the total extragalactic contribution along FRB-anchored sightlines, $\mathrm{DM}_{\rm obs}$, and the cosmic contribution along random sightlines, $\mathrm{DM}_{\rm rand}$.
However, deconvolving equation~(\ref{eq:host_def}) directly to obtain $\mathrm{DM}_{\rm host}$ is numerically ill-conditioned, since with an increasing variance of the cosmic contribution the sampling noise of a finite set of DM sightlines gets amplified.
The deconvolution also requires FRB-anchored sightlines that extend all the way to the observer.

We therefore make the following assumptions.
We split every sightline at a comoving distance $\chi_{\rm max}$, and assume that beyond $\chi_{\rm max}$ an FRB-anchored sightline is statistically indistinguishable from a random one, and that the segment beyond $\chi_{\rm max}$ is independent of the segment inside $\chi_{\rm max}$.
This is motivated by the fact that the host-gas cross-correlation function decays with distance from the host, so that the electron density along FRB-anchored sightlines approaches the cosmic mean.
This was also tested directly by \citet{Konietzka_2025}, who compared sightlines that start in star-forming or massive halos with sightlines that start at random positions, finding that the resulting cosmic DM distributions do not differ above the percent level. 
With these assumptions, equation~(\ref{eq:host_def}) reduces to:
\begin{equation}\label{eq:host_short}
  \mathrm{DM}_{\rm obs}(0,\chi_{\rm max}) = \mathrm{DM}_{\rm host} + \mathrm{DM}_{\rm rand}(0,\chi_{\rm max}).
\end{equation}

For a length $\chi_{\rm max}$ small enough that the scatter of $\mathrm{DM}_{\rm rand}(0,\chi_{\rm max})$ is negligible compared to that of $\mathrm{DM}_{\rm host}$, the random segment can be replaced by its mean, such that we finally obtain
\begin{equation}\label{eq:final_host_definition}
  \mathrm{DM}_{\rm host} \simeq \mathrm{DM}_{\rm obs}(0,\chi_{\rm max}) - \langle \mathrm{DM}_{\rm rand}(0,\chi_{\rm max}) \rangle.
\end{equation}

The approximations we made above place opposite requirements on $\chi_{\rm max}$.
It has to be large enough to enclose the gas that is correlated with the host, since otherwise the amount of $\mathrm{DM}_{\rm host}$ will be underestimated.
However, $\chi_{\rm max}$ also has to be small enough that $\mathrm{DM}_{\rm rand}(0,\chi_{\rm max})$ remains narrow compared to $\mathrm{DM}_{\rm host}$.
We adopt a comoving \mbox{$\chi_{\rm max} = 5\,\Mpch$} for all three simulations.
By varying $\chi_{\rm max}$ over several $\mathrm{Mpc}$ we find that the exact choice of the distance does not affect our results beyond the percent level. 
We confirm that the host DM signal is converged at our choice of $\chi_{\rm max}$ and note that the substantial majority of the signal already arises within less than $1\,\Mpch$ of the start position.

So far, when we discussed the host DM, we always referred to the observed dispersion measure contribution.
In contrast, we can also define a host DM component that is measured in the rest frame of the host galaxy, i.e., at the redshift at which the FRB originated.
This means that the overall amount of DM gets altered by a factor of $(1+z)$, leading to 
\begin{equation}\label{eq:host_rest_frame}
  \mathrm{DM}_{\mathrm{host}}^{\mathrm{rest}}(z) = \mathrm{DM}_{\mathrm{host}}^{\mathrm{obs}}(z)\,(1+z).
\end{equation}
In what follows, we will always refer to the observed host DM unless stated otherwise.

\begin{figure*}[]
    \centering
    \includegraphics[width=1.0\textwidth]{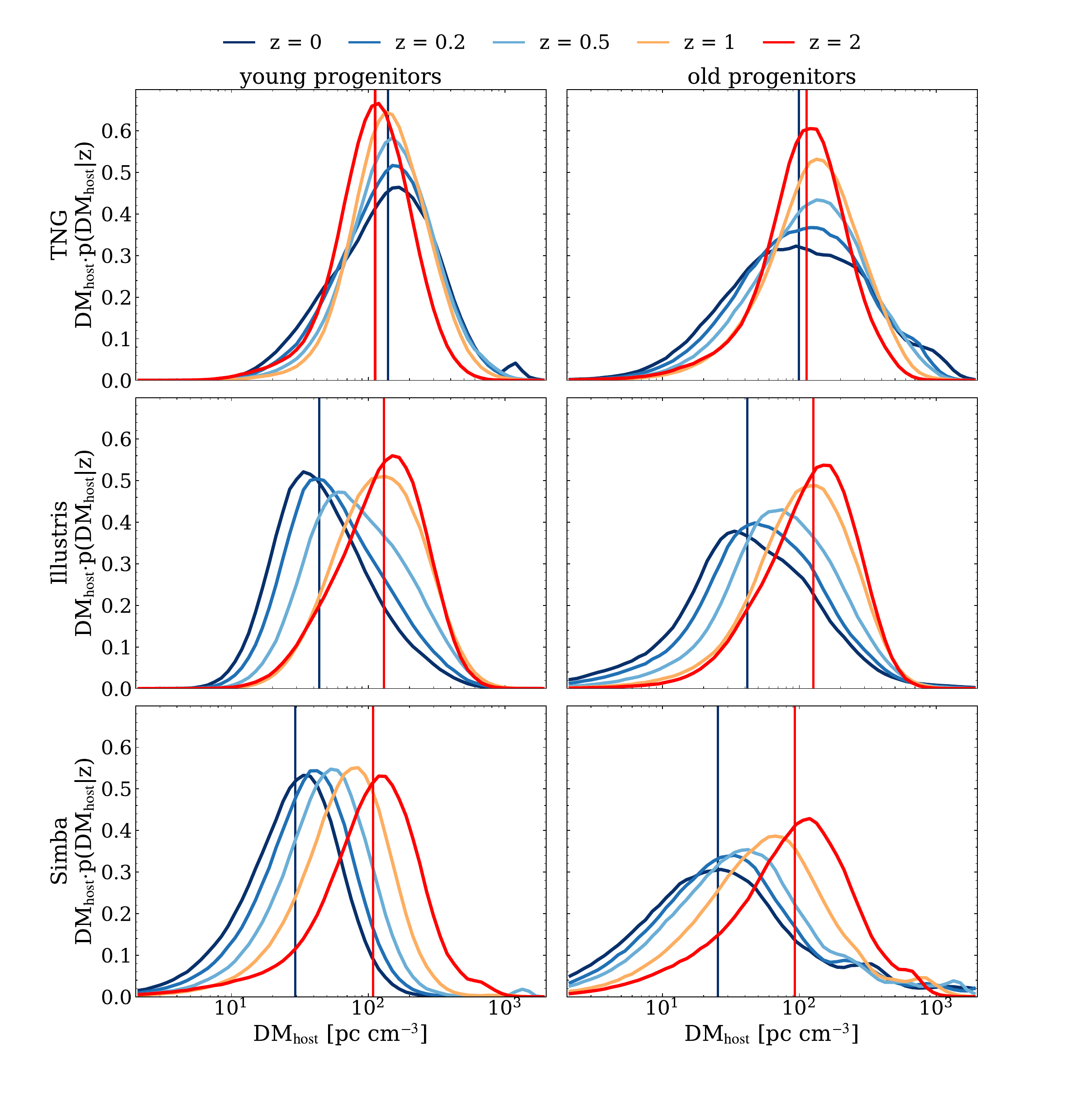}
    \caption{\textbf{The full host distribution function across redshift.}
    Each row shows the observed host DM PDF of one simulation, TNG, Illustris, and Simba from top to bottom.
    The two columns correspond to young and old progenitors, respectively.
    The colors encode the redshift.
    Two vertical lines per panel mark the medians at redshifts $z=0$ and $z=2$ in the corresponding color.
    The PDFs generally shift towards higher DM with increasing redshift. 
    This behavior is quantified by the median and width evolution in Figure \ref{fig:4_host_moments}.
    The Simba panel for old progenitors illustrates the origin of its large mean-to-median ratio. 
    Outside of a narrow core, the PDF retains weight at around $10^3\,\mathrm{pc\,cm^{-3}}$ across redshifts.
    \label{fig:3_host_pdf_evolution}}
\end{figure*}

\subsection{Treatment of High-density Gas Cells}\label{subsec:highdensitycells}

The only remaining question of how to define the host DM in hydrodynamical simulations is the treatment of cells whose thermodynamic state is governed by the subgrid prescriptions of the simulation.
In our case, these are cells at densities above the star formation threshold of the corresponding simulation (see also Section \ref{sec:sims}).
To deal with these cells, there are two different approaches, both of which have been applied previously.

One way is to rely on the subgrid model to estimate the relevant quantity, here the electron abundance.
Within this approach, \citet{Jaroszynski_2020_host} and \citet{Theis_2024_host} adopt the electron abundance stored in the simulation output for all gas cells.
Other studies, namely \citet{Zhang_2020_host}, \citet{Mo_2023_host}, and \citet{Kovacs_2024_host}, invert the underlying subgrid model, in their case the model from \citet{Springel_Hernquist_2003}.

We argue that both the abundance and spatial distribution of free electrons in dense and star-forming gas are highly uncertain in these simulations.
For example, regions with enhanced electron densities such as H\,\textsc{ii} regions are present on parsec and sub-parsec scales, which are far below the resolution limits of the simulations analyzed in this work and in the previous studies mentioned above.
We therefore caution against interpreting simulated host DM distributions without accounting for the substantial uncertainties associated with the treatment of dense and star-forming gas.

The other way of treating the high-density cells is to assume that they are fully neutral \citep[see e.g.,][]{Leung_2025_host}.
This is motivated by observations, which imply that only a small fraction of the gas in the dense mid-plane is ionized \citep{Ferriere_2001,Gaensler_2008,Haffner_2009}.
We follow this approach here.
Importantly, this way of treating the densest cells retains a substantial fraction of the ISM contribution to the host DM by accounting for all ionized gas below the star formation density threshold\footnote{We note that \citet{Leung_2025_host} instead remove all gas within $0.1\,r_{200}$ of each halo, a radial cut that not only removes all high-density cells, but also most of the ISM.}.
However, this also implies that we should interpret the derived host DM values as lower limits, since an additional small-scale ISM contribution, for example from unresolved H\,\textsc{ii} regions, or a circumburst contribution from electrons directly around the FRB's progenitor, could in principle always increase the overall host DM contribution.

\section{Imprints of Baryonic Feedback on the Host DM Distribution}\label{sec:DMdistribution}

We present the host DM distributions obtained from our forward modeling in  Figure~\ref{fig:3_host_pdf_evolution} for all three simulation suites and both  FRB progenitor populations at five different redshifts.
The distributions exhibit substantial differences across the physical models, both in their statistical properties at a given redshift and in their evolution with cosmic time.
In this section, we investigate to what extent these differences reflect the redistribution of baryons by feedback.

We classify feedback as moderate or strong based on the extent to which it expels gas from halos.
According to this metric, TNG shows moderate feedback, whereas Illustris and Simba exhibit strong feedback.
For more details about the different feedback models implemented in the three simulations, we refer the reader to \citet{Konietzka_2026b}. 

We begin by characterizing the PDFs from Figure~\ref{fig:3_host_pdf_evolution} in terms of their amplitude and width (Section~\ref{subsec:host_ampl}) and relate the differences between simulations and progenitor populations to the gas content of the host halos (Section~\ref{subsec:host_halo_mass}).
Based on this physical understanding, we examine the extent to which the host DM distributions can be approximated by a lognormal distribution (Section~\ref{subsec:host_shape}) and investigate whether knowledge of the star formation rate of the host galaxy can improve our predictions of the host DM of individual FRBs (Section~\ref{subsec:host_star_formation_rate}).
Finally, we turn to one of the central results of this work (Section~\ref{subsec:host_evolution}), showing that the host DM is evolving with redshift in all three simulations and that its evolution deviates substantially from the commonly assumed $(1+z)^{-1}$ scaling.
We introduce a new parametrization to describe this evolution and explore how it reflects the efficiency of feedback-driven gas removal from halos.

\begin{figure*}[]
    \centering
    \includegraphics[width=1.0\textwidth]{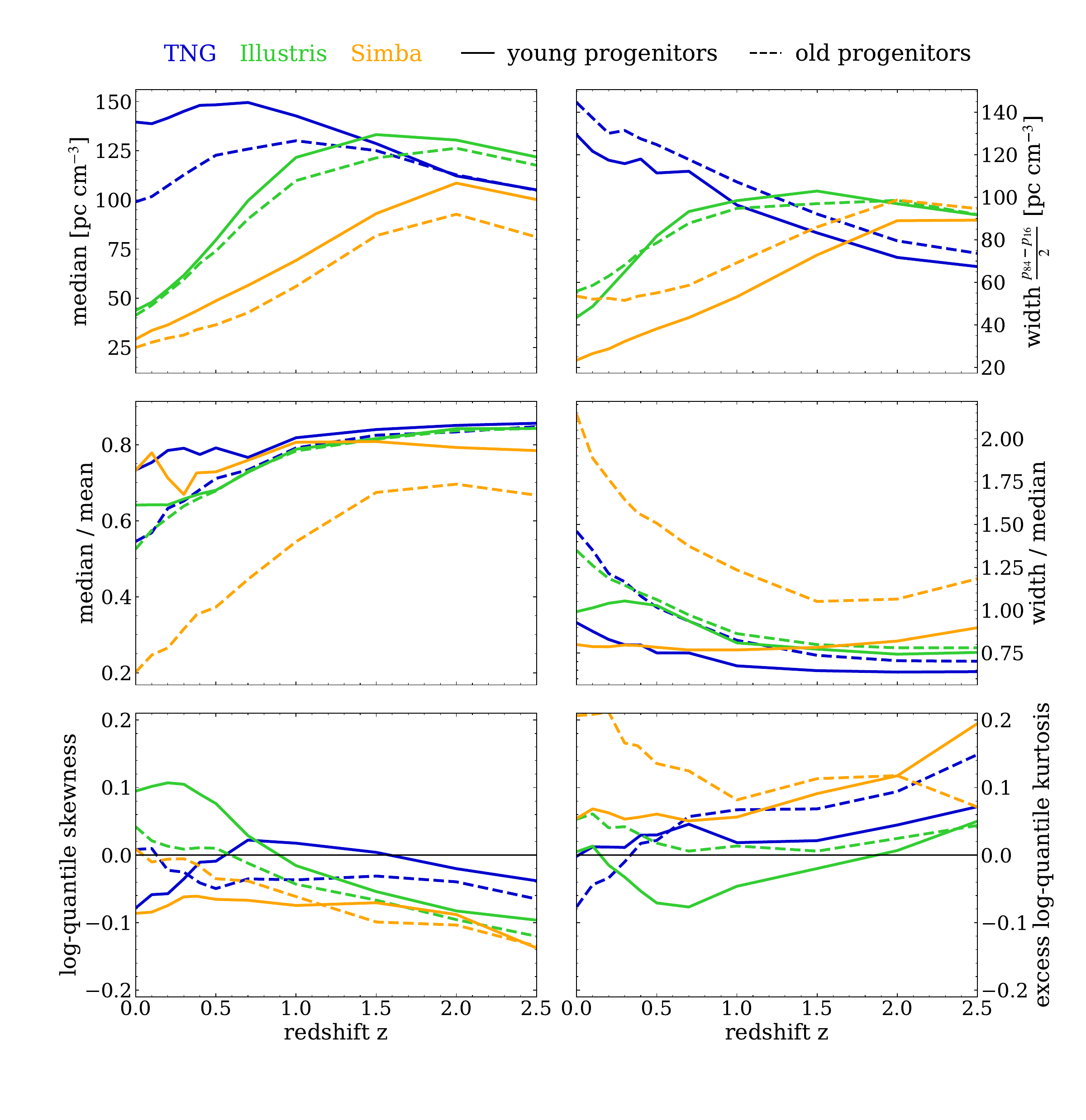}
    \caption{\textbf{Distribution statistics of the host DM.}
    \textbf{Upper panels:} We show the redshift evolution of the median and the percentile half-width. 
    The resulting evolutions are primarily separated by the underlying physical model.
    At $z\lesssim1$, the moderate feedback model of TNG (blue) exhibits the highest median and the largest width.
    Illustris (green) and Simba (orange) show much smaller DM values and are distributed over a narrower range, with Illustris producing generally higher and more extended values than Simba.
    There is a weaker separation by the progenitor population.
    At low redshifts, across all models, the old progenitor population (dashed lines) leads to a smaller median and larger width, compared to young progenitors (solid lines).
    The median rises with redshift across models and progenitors for $z\lesssim1$.
    This is the opposite behavior to the commonly assumed $(1+z)^{-1}$ decline (see also Figure \ref{fig:8_host_best_fit_evolution}).
    \textbf{Middle panels:} We show the ratio of the median to the mean, and the ratio of the width to the median. 
    FRBs from old progenitors have a systematically higher relative width and show a larger deviation of the mean from the median than those from young progenitors.
    A very high DM tail in the case of Simba with old progenitors leads to a strong deviation of the mean from the median.
    \textbf{Lowest panels:} We show the quantile-based skewness and excess kurtosis evaluated on $\ln(\mathrm{DM})$. 
    The horizontal line marks the value expected for a lognormal distribution.
    We see that the lognormal form presents a fair approximation in an averaged sense across redshift.
    See also Figure \ref{fig:6_shape_lognormal}.
    \label{fig:4_host_moments}}
\end{figure*}

\subsection{Amplitude and Width of the Signal}\label{subsec:host_ampl}

In the upper two panels of Figure~\ref{fig:4_host_moments}, we show the median and percentile width for TNG in blue, for Illustris in green, and for Simba in orange.
We define the percentile width as half the difference between the 84th and 16th percentiles, leading to
\begin{equation}\label{eq:width}
  \tilde{\sigma}_{\mathrm{p}}(\cdot) = \frac{p_{84}(\cdot) - p_{16}(\cdot)}{2},
\end{equation}
where $p_x$ denotes the $x$th percentile of the host DM distribution.
The solid and dashed lines correspond to FRBs tracing young and old stellar populations, respectively (see Section~\ref{sec:methodhost}).

We find substantial differences in the amplitude and width of the host DM distributions across the three simulation suites.
In all cases, the first stated number corresponds to the young population, followed by the value for the old population in parentheses.
At redshift $z=0$, TNG reaches median values of about $140\,\uDM$ ($99\,\uDM$).
The corresponding medians are considerably lower in Illustris with $44\,\uDM$ ($41\,\uDM$) and in Simba with $29\,\uDM$ ($25\,\uDM$).
The percentile widths follow a similar trend with $129\,\uDM$ ($145\,\uDM$) for TNG, $43\,\uDM$ ($56\,\uDM$) for Illustris, and $23\,\uDM$ ($54\,\uDM$) for Simba.

The differences in amplitude between the three simulations are much less pronounced at higher redshifts, implying distinct evolutions with cosmic time.
As can be seen in Figure~\ref{fig:3_host_pdf_evolution}, the position of the peak of the TNG PDFs evolves only weakly between $z=2$ and $z=0$, whereas the PDFs of Illustris and Simba shift substantially towards lower DMs, with their medians decreasing by a factor of about three to four.
We attribute this divergence towards late cosmic times to the different baryonic feedback implementations.

In Illustris, the efficient radio-mode AGN feedback at late times removes a substantial fraction of the gas from group-scale halos \citep{Genel_2014, Haider_2016}.
Similarly, in Simba, AGN jet feedback becomes increasingly efficient at $z\lesssim 2$, progressively evacuating gas from halos \citep{Sorini_2022}.
In contrast, the more moderate feedback implementation in TNG allows halos to retain a larger fraction of their gas \citep{Weinberger_2017_TNGmethods,Oppenheimer_2021, Ayromlou_2023}.
The overall amplitude and evolution with redshift of the host DM therefore provide an observational probe of feedback-driven baryon redistribution over cosmic time.
We explore the halo mass dependence of this signal in Section~\ref{subsec:host_halo_mass} and quantify its redshift evolution in Section~\ref{subsec:host_evolution}.

In addition to the differences between the simulation suites, we find systematic differences between the two FRB progenitor populations.
As shown in the middle left panel of Figure~\ref{fig:4_host_moments}, across all three simulations, the older progenitors lead to a larger deviation of the DM mean from the median compared to their young counterparts.
Furthermore, the old population FRBs exhibit larger relative percentile widths at all redshifts and larger absolute widths at small redshifts (see the upper right and middle right panels of Figure~\ref{fig:4_host_moments}).

These differences are particularly strong in Simba, where the PDF resulting from an old FRB population reaches a relative width of about~$2$ at $z=0$, and the mean exceeds the median by a factor of about~$5$.
As can be seen in the lower right panel of Figure~\ref{fig:3_host_pdf_evolution}, this distribution function exhibits a narrow core and an extended high-DM tail.
This illustrates how strongly the mean host DM can be affected by a relatively small fraction of high-DM sightlines.
The median therefore provides a more robust measure of the typical host DM.

\subsection{Dependence on Underlying Halo Mass}\label{subsec:host_halo_mass}

\begin{figure}[]
    \centering
    \includegraphics[width=\columnwidth]{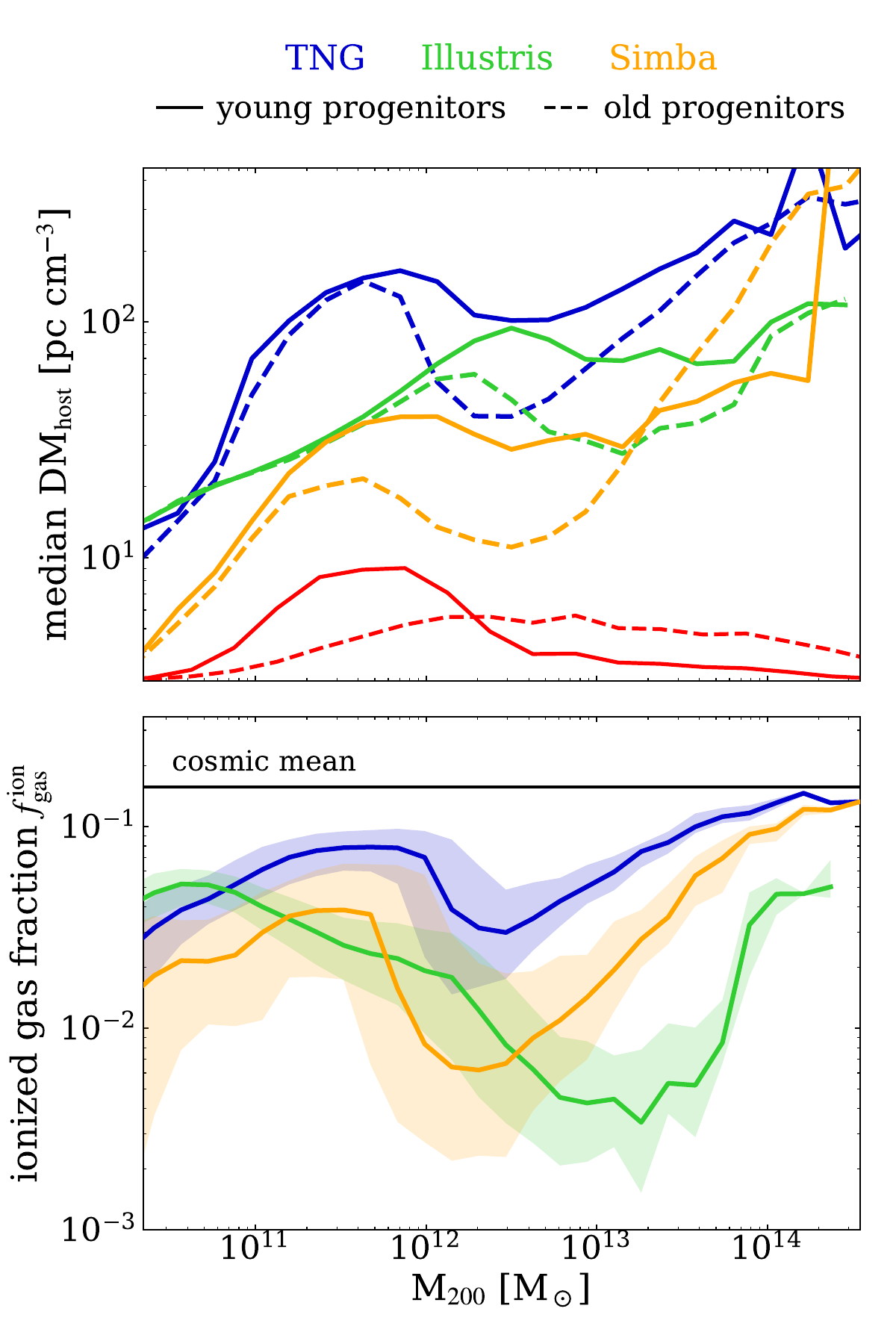}
    \caption{\textbf{Host DM and the ionized gas fraction as a function of halo mass.}
    \textbf{Upper panel:} We show the median host DM at $z=0$ as a function of the total halo mass ($\rm M_{200}$) for TNG in blue, Illustris in green and Simba in orange.
    The line styles denote the progenitor population, solid for young progenitors and dashed for old progenitors.
    $\rm M_{200}$ denotes the mass enclosed within $r_{200}$, the radius within which the mean density is $200$ times the critical density of the Universe at the corresponding redshift.
    The red curves at the bottom of the panel show the distribution of host halo masses of the two populations, averaged over the three simulations (see Figure \ref{fig:2_host_dist_PDF}).
    For TNG and Simba the old progenitors show a dip between $10^{12}$ and $10^{13}\MS$, followed by a rise towards the cluster scale.
    Illustris shows a weaker dip at higher halo masses, at around $10^{13.5}\MS$.
    The dip is less pronounced for young progenitors.
    \textbf{Lower panel:} We show the ionized gas fraction of the halos as a function of halo mass. 
    The ionized gas fraction is defined as the ratio of the gas mass within $r_{200}$, weighted by its electron abundance relative to full ionization, to $\rm M_{200}$.
    The lines show the median and the shaded bands the 16th to 84th percentile range.
    The black horizontal line marks the cosmic mean baryon fraction.
    The dips in the host DM coincide with the halo masses at which baryonic feedback removes gas from the halos, while at the cluster mass scale the deeper potentials are able to retain the gas.
    \label{fig:5_DM_median_fgas}}
\end{figure}

To understand the differences in the amplitude and width of the host DM distributions discussed in the previous section, we examine how the host DM depends on the gas content of the underlying halos.
In the upper panel of Figure~\ref{fig:5_DM_median_fgas}, we show the median host DM at $z=0$ as a function of total halo mass, while in the lower panel we display the corresponding ionized gas fractions.
The red curves at the bottom of the upper panel correspond to the distribution of host halo masses.
As discussed in Section~\ref{subsec:startpositions} and shown in Figure~\ref{fig:2_host_dist_PDF}, young FRB progenitors mainly reside in halos with masses between $10^{11}$ and $10^{12.5}\MS$, whereas the old progenitor population probes halos with masses between $10^{11}$ and $10^{14}\MS$.

By comparing the two panels of Figure~\ref{fig:5_DM_median_fgas}, we find for the old progenitor population (dashed lines) in TNG (blue) and Simba (orange) that the host DM follows the same trend with halo mass as the gas fractions.
In both simulations, the median host DM exhibits a pronounced dip at halo masses between $10^{12}$ and $10^{13}\MS$.
This coincides with the mass regime in which AGN feedback efficiently removes gas from halos, reducing the halo gas fractions and with that the electron column densities probed by the FRBs.
At higher masses, the increasingly deep gravitational potential wells make gas removal less efficient, such that both the gas fraction and the host DM rise again.
In other words, the FRBs trace the gas fraction in the halos in this regime.

\begin{figure}[]
    \centering
    \includegraphics[width=\columnwidth]{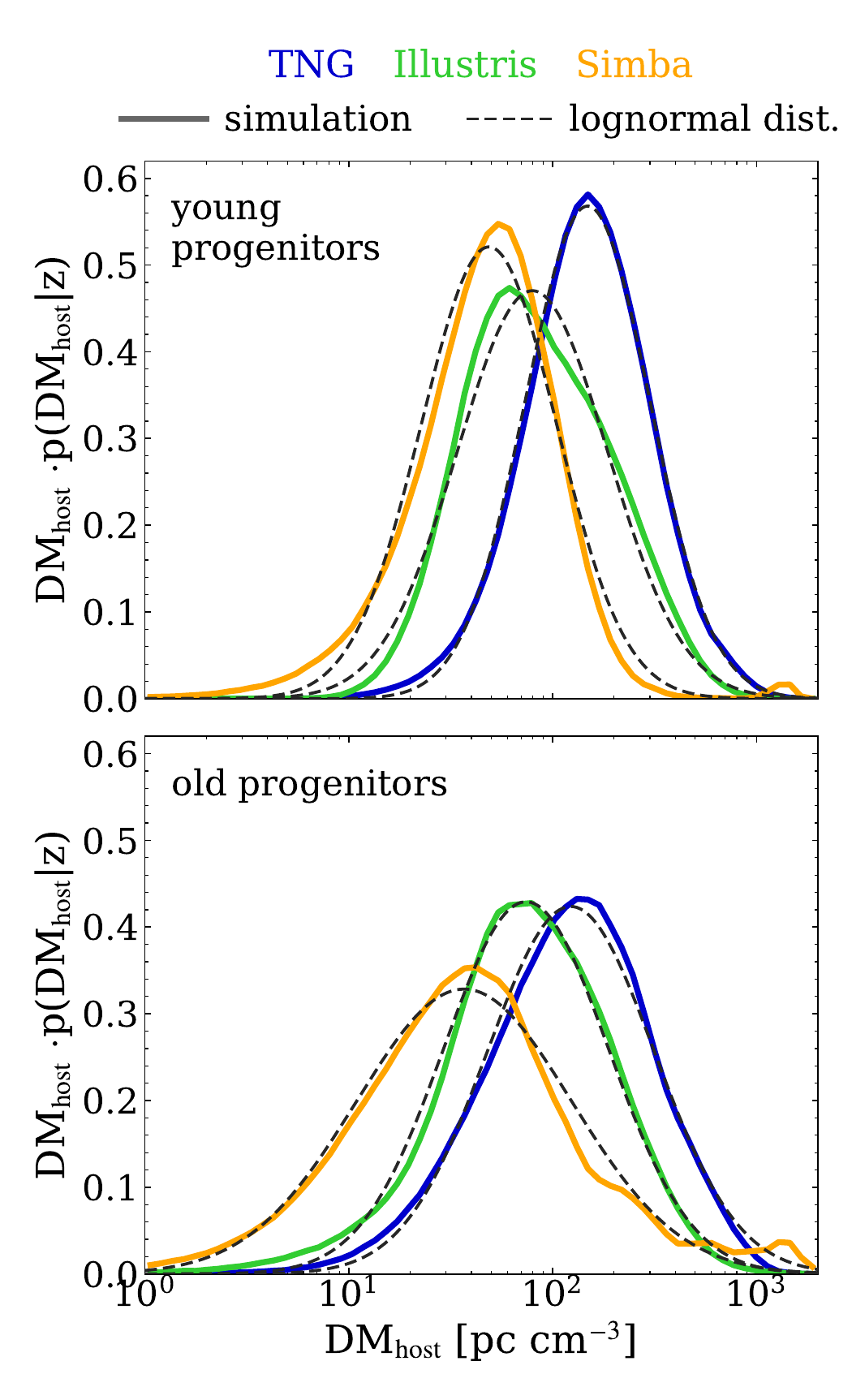}
   \caption{\textbf{The shape of the host DM distribution.}
    \textbf{Upper panel:} We show the distribution of the host DM at $z=0.5$ for young progenitors for TNG in blue, Illustris in green and Simba in orange.
    The dashed black lines represent the corresponding lognormal distributions.
    \textbf{Lower panel:}
    Same as the upper panel but for the old FRB population.
    We see overall that the lognormal shape reproduces the distributions of all three simulations for both progenitor populations.
    \label{fig:6_shape_lognormal}}
\end{figure}

For FRBs arising from young progenitors, the picture changes slightly.
While old progenitors can reside in both quenched and star-forming galaxies, young progenitors mainly reside in the latter by construction.
In this case, the enhanced electron densities in the resolved ISM and the inner CGM can partially compensate for the depletion of gas on halo scales, such that the young progenitors probe more gas-rich environments.
As a consequence, the strong dip seen for the old progenitor population is reduced to a plateau or a much shallower dip for the young population.

In the case of Illustris the halo gas fractions exhibit a pronounced minimum at group scales. 
However, the corresponding host DMs show only a relatively weak dip for both progenitor populations.
This is due to the fact that the radio-mode AGN feedback model in Illustris deposits hot bubbles at about $100 \,\rm kpc$ from the halo center \citep{Sijacki_2007, Vogelsberger_2013_Illustris}.
While this feedback mechanism efficiently expels gas from groups and clusters, it can leave a residual gas component in their central regions, contributing to the inefficient quenching of galaxies in Illustris at $z=0$ \citep{Genel_2014, Vogelsberger_2014, Nelson_2015}.
This suggests that a large fraction of the FRBs resides in star-forming galaxies for both the young and the old progenitor population.
Therefore, the strong depletion of gas on halo scales is less apparent in the host DM signal and the differences between the two progenitor populations are smaller than in TNG and Simba.
The host DMs of young FRB progenitors are slightly higher since their starting points are closer to the center of the halo compared to those of old progenitors.

The presented comparison between the two panels in Figure~\ref{fig:5_DM_median_fgas} explains why the young progenitors generally lead to higher host DMs than old progenitors, particularly in the mass regime where AGN feedback is most efficient at removing gas from halos.
The host DM is therefore not only sensitive to the total gas content of a halo but also to the spatial distribution of its gas relative to the FRB progenitors.

Moreover, we can also explain the variations in the distribution widths discussed in Section~\ref{subsec:host_ampl}. 
The large contrast between the low electron column densities at the dip and the high column densities at lower and higher halo masses results in a broader host DM distribution for the old progenitor population compared to the young one.

The variation of the host DM across halo masses is particularly significant for the old progenitor population in Simba, where the median increases by a factor of almost $20$, from about $10\,\uDM$ at the location of the dip to about $200\,\uDM$ towards the high-mass cluster end.
By contrast, TNG and Illustris vary between the dip and the high-mass end only by factors of $6$ and $3$, respectively.
This is the underlying reason why Simba shows, in addition to its narrow core, a wide extent at the high-DM end and why its mean differs from the median by a factor of $5$.

Another key point is revealed by comparing the two panels in Figure \ref{fig:5_DM_median_fgas}.
The FRB host dispersion measures have the potential to probe the baryon distribution in low-mass halos.
In particular, the halo mass regime at and below $10^{12}\,\MS$ is difficult to access through conventional probes of halo gas, such as X-ray observations or measurements of the kSZ effect \citep{Hadzhiyska_2025, Popesso_2026}.
In contrast, a substantial fraction of FRBs arising from young progenitors probe precisely this mass regime.
Measurements of the FRB host DM therefore offer a new path to probe the gas distribution of low-mass halos and may help to constrain the efficiency of baryonic feedback in a regime that is otherwise difficult to probe observationally.

\subsection{Shape of the Distribution Function}\label{subsec:host_shape}

Following the discussion above, we address the full distribution shape in this section.
It has previously been assumed that the host PDF is well described by a lognormal distribution \citep[see, e.g.,][]{Macquart_2020, James_2022_zDM, Connor_2025}.
With the full distribution functions available across all three simulations we can test that assumption.
We show in Figure \ref{fig:6_shape_lognormal} the resulting distribution functions across all six implementations at redshift $z=0.5$, with the lognormal PDF overlaid with dashed lines in black.
The free parameters of the lognormal PDF were inferred from the median and percentile width (see equation~(\ref{eq:width})) of the underlying data.
We find that the lognormal fits the data well across simulation suites and progenitor populations.

However, when we look in detail, we see that at the low-DM end and in the high-DM tail, the PDF is not perfectly described by the lognormal form.
This already becomes clear following the discussion of the Simba PDF for old progenitors.
Due to a huge difference in electron densities between different halo masses in Simba, this PDF consists of a narrow core with a wide extent at the high-DM end.
While the core is well described by the lognormal, the approximation underestimates the high-DM tail.

The differences between the PDFs and the lognormal distribution become even clearer when we look at the two bottom panels of Figure \ref{fig:4_host_moments}.
We show here the quantile-based skewness and kurtosis, evaluated on the natural logarithm of the data, such that the statistics become robust against a few sightlines that can dominate the classical moments.
We define the skewness, shown in the lower left panel, as 
\begin{equation}\label{eq:skewness}
  \gamma(\cdot) = \frac{p_{75}(\cdot) + p_{25}(\cdot) - 2\,p_{50}(\cdot)}{p_{75}(\cdot) - p_{25}(\cdot)},
\end{equation}
and the excess kurtosis, displayed in the lower right panel, as
\begin{equation}\label{eq:kurtosis}
    \kappa(\cdot) = \frac{p_{87.5}(\cdot)-p_{62.5}(\cdot)+p_{37.5}(\cdot)-p_{12.5}(\cdot)}
    {p_{75}(\cdot)-p_{25}(\cdot)}-\kappa_0,
\end{equation}
where $p_x$ denotes the $x$th percentile of the log-transformed host DM distribution.
We use $\kappa_0 = 1.2331$, such that $\kappa$ equals zero for a lognormal distribution.

If the data were truly lognormal, we would expect all simulations to lie at zero.
We see that across redshift there are small deviations in the kurtosis and skewness.
This implies that the distributions are slightly asymmetric in $\ln(\mathrm{DM})$ and carry somewhat more or less weight in their flanks than a lognormal of the same median and width.
At small redshifts $z\lesssim 0.5$, for example, we see additional weight at the high-DM end in the Illustris PDF for old progenitors and in both Simba PDFs, giving them positive excess kurtosis in this regime.

At $z\gtrsim1.5$ the skewness falls below the value expected for a lognormal distribution in all three simulations, while the excess kurtosis is $\gtrsim0$.
In terms of the host DM distribution itself, this suggests a weaker right-skewness and a more pronounced core compared to a lognormal distribution of the same median and width.
Both trends correspond well to the picture in which, at these early times, the densest structures in the simulations have not yet assembled.

Overall, the two bottom panels of Figure \ref{fig:4_host_moments} show that the deviations from the lognormal are small and show no systematic trend across redshifts or simulations that could easily be corrected for.
We therefore regard the lognormal parametrization as a good approximation, on average, across simulations and progenitor populations.

We conclude by noting that the lognormal form has the practical advantage that the evolution of the median and the width is sufficient to describe the full distribution across redshift.
We discuss the details of the redshift evolution in Section \ref{subsec:host_evolution}.

\begin{figure}[]
    \centering
    \includegraphics[width=\columnwidth]{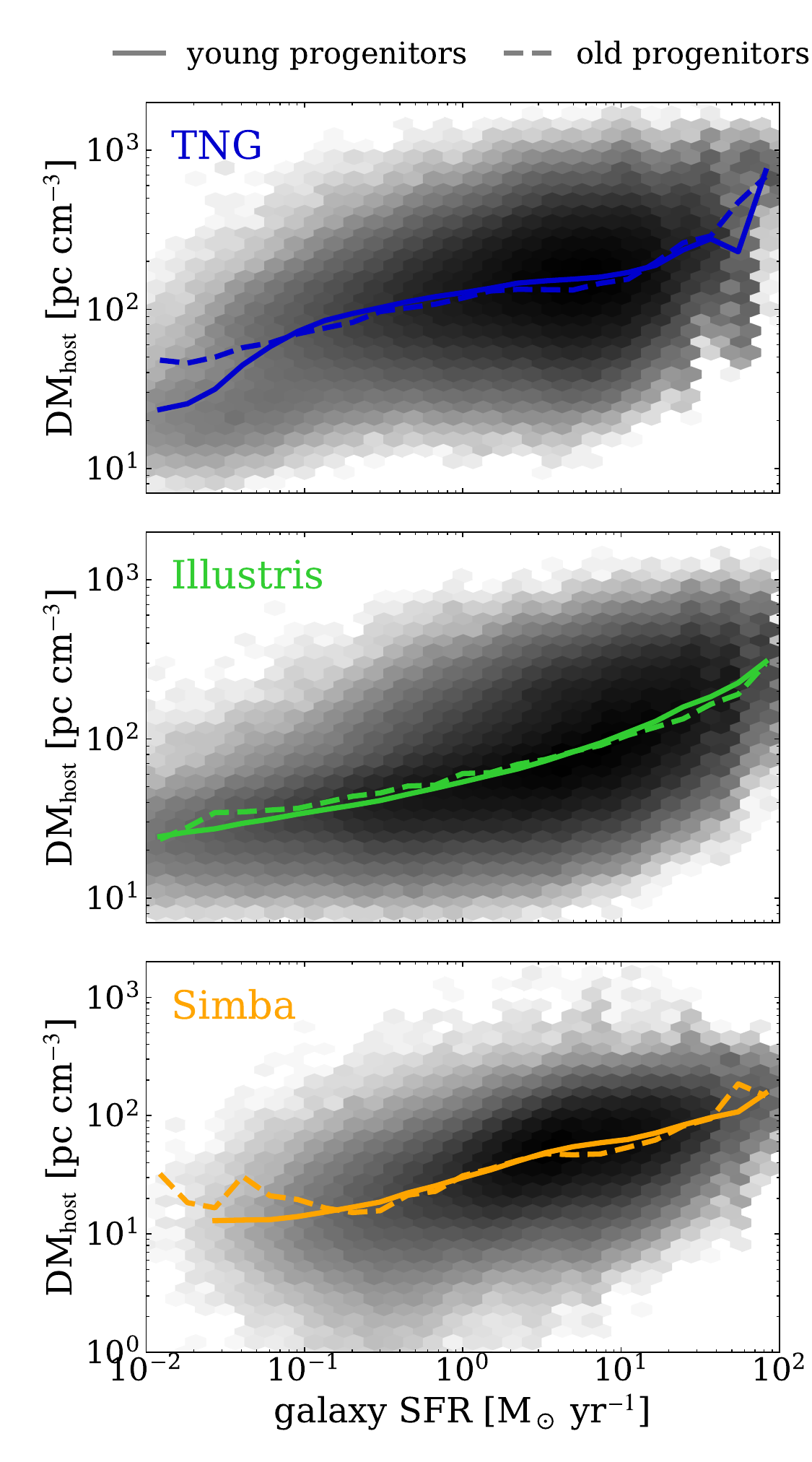}
   \caption{\textbf{Correlation between the host DM and the star formation rate of the host galaxy.}
    The panels show the host DM against the star formation rate of the host galaxy at $z=0.5$ for TNG, Illustris and Simba from top to bottom.
    The grey background histograms display the distribution of sightlines for young FRB progenitors on a logarithmic scale.
    The colored lines show the median host DM in bins of the star formation rate, solid for young progenitors and dashed for old progenitors.
    The host DM is positively correlated with the star formation rate of the galaxy from which the FRB originates.
    Across simulations, the stronger feedback models, Simba and Illustris, produce a steeper relation than TNG.
    \label{fig:7_SFR_corr}}
\end{figure}

\subsection{Dependence on the Star Formation Rate of the Host Galaxy}\label{subsec:host_star_formation_rate}

Before we focus on the redshift evolution of the host DM, we investigate whether an additional observable can constrain the host DM of an individual FRB at redshift $z$ more tightly than the distribution $p\left(\mathrm{DM}_{\mathrm{host}}|z\right)$ alone.

We demonstrate that the star formation rate of the host galaxy is well suited for this across all three numerical simulations.
We find a positive correlation between the star formation rate of the host galaxy and the observed host DM \citep[see also][for the TNG model]{Theis_2024_host}.
In particular, this means that the more stars a galaxy is forming at a given time, the higher the host DM we should expect from an FRB emitting a radio signal from that host.
We quantify the correlation at a given redshift $z$ with the following power law in the star formation rate (SFR):

\begin{equation}\label{eq:relation_SFR_1}
  \ln\left(\mathrm{DM}\right) = \delta\,\ln\left(\mathrm{SFR}\right) + \mu_0,
\end{equation}
where $\mu_0$ is a constant and $\delta$ corresponds to the slope of the scaling relation. 

We find that this scaling law describes both the median and the width of the data well across redshifts from $z=0$ up to $z=1$ and for $0.1\le\mathrm{SFR}\le15\,\mathrm{M_\odot\,yr^{-1}}$.
The two values for $\delta$ (one for the median and one for the width) both remain approximately constant between redshifts $0$ and $1$.
In Figure \ref{fig:7_SFR_corr} we show the scaling relation at redshift $z=0.5$ for all three simulations, and both progenitor populations.
The background histograms display in grey the distribution function for young progenitors.
The values for $\delta$ at redshift $z=0.5$ are $0.16$ and $0.15$ for TNG, $0.25$ and $0.21$ for Illustris, as well as $0.34$ and $0.32$ for Simba.
These values refer to the median relation.
The first value corresponds to young and the second to old progenitors.

The correlation between observed host DM and star formation rate is not an artifact arising from our sightline placement.
This becomes especially clear as the old progenitors, which originate at star particles rather than in star-forming gas, follow the same relation as the young progenitors.
Both progenitor populations therefore probe the same underlying relation, namely that the star formation rate of the host is a proxy for the gas content of its halo.

\begin{figure*}[]
    \centering
    \includegraphics[width=1.0\textwidth]{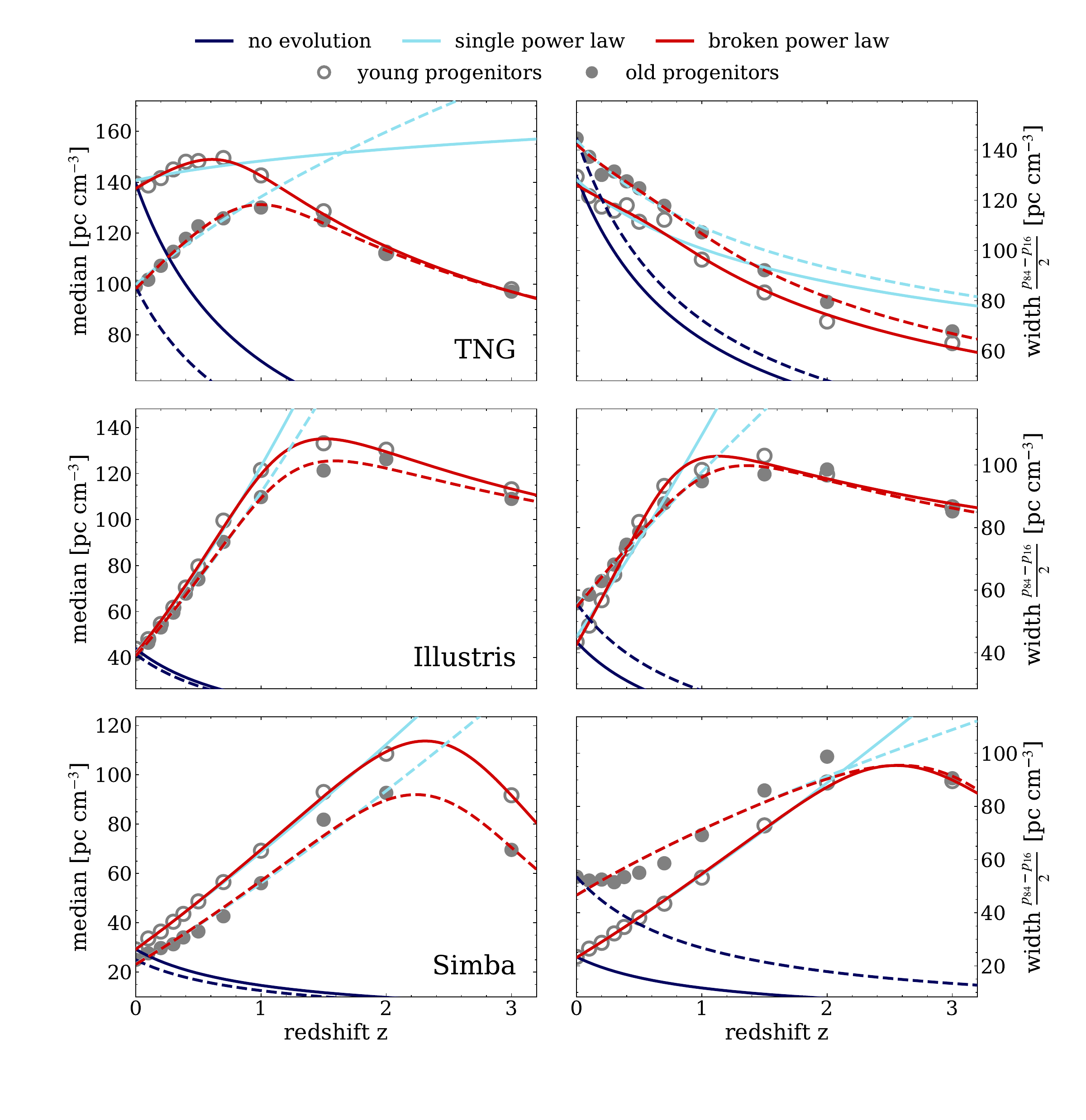}
    \caption{\textbf{A broken power law describes the host evolution with redshift.}
    The left column shows the median and the right column the width $(p_{84}-p_{16})/2$ of the observed host DM against redshift, for TNG, Illustris and Simba from top to bottom.
    The grey open (young progenitors) and filled (old progenitors) dots correspond to the simulation data.
    The broken power law (BPL) model, defined by equation (\ref{eq:host_model_2}), is shown in red, the single power law (SPL) model, defined by equation (\ref{eq:host_model_1}), is presented in light blue, and the non-evolving (NE) model with its fixed slope of $-1$ is displayed in dark blue.
    The best-fit parameters are listed in Table \ref{tab:best_fit_values}.
    The BPL model reproduces both statistics over the full fitting range, and the SPL model is sufficient over the low-redshift fitting range, which is $z \lesssim 1$ for TNG and Illustris and $z \lesssim 2$ for Simba.
    The NE model fails to reproduce the redshift evolution in all three simulations.
    \label{fig:8_host_best_fit_evolution}}
\end{figure*}

\subsection{The Evolution of the Signal with Redshift}\label{subsec:host_evolution}

In this section we present one of the key results of this paper.
It is generally assumed that the FRB host dispersion measure does not evolve in the rest frame of the source \citep[e.g.,][]{Macquart_2020, James_2022_zDM, Connor_2025}.
This leads to the assumption that the observed FRB host DM is declining with redshift according to $(1+z)^{-1}$ (see also Section \ref{sec:methodhost}). 
Initial approaches to exploring host evolution across redshift using hydrodynamical simulations \citep{Jaroszynski_2020_host, Zhang_2020_host, Mo_2023_host, Theis_2024_host, Kovacs_2024_host} focus on small box volumes, a specific type of host galaxy, or a single physical model, such that a clear picture of whether and how strongly the host evolves across the latest models has not yet emerged.

In this work we study the host DM across three different simulation suites and find a consistent picture emerging across the physical models.
We introduce the following model to describe the host evolution, which is based on a broken power law:
\begin{equation}\label{eq:host_model_2}
  \mathrm{DM}^{\rm BPL}(z) = \mathrm{DM}_0^{\rm BPL}(1+z)^{\alpha_1} \left(1+\left(\frac{1+z}{1+z_b}\right)^{w}\right)^{\frac{\alpha_2-\alpha_1}{w}}.
\end{equation}
According to equation (\ref{eq:host_model_2}), for redshifts well below the break redshift $z_b$, the DM will evolve as $(1+z)^{\alpha_1}$.
Well above the break redshift ($z\gg z_b$) we obtain an evolution that follows $(1+z)^{\alpha_2}$.
In other words, $\alpha_1$ and $\alpha_2$ determine the slopes of the evolution to the left and right of $z_b$.
$\mathrm{DM}_0^{\rm BPL}$ is the amplitude of the relation, and we note that at redshift $z=0$, $\mathrm{DM}^{\rm BPL}(0) \approx \mathrm{DM}_0^{\rm BPL}$.
We will refer to the model described by equation~(\ref{eq:host_model_2}) as the broken power law (BPL) model.

We set the smoothness of the power-law transition, which is described by $w$, equal to $w=10$.
This can be motivated in the following way.
For a given value of $w$, the redshift range $z_b \pm \Delta z$ over which the transition occurs is approximately given by
\begin{equation}\label{eq:host_model_deltaz}
  \Delta z \approx (1+z_b)\,\sinh{\left(2\,w^{-1}\right)}.
\end{equation}
If the transition covers about a quarter of the fitted range $0 \le z \le 3$, which ensures that both power-law slopes are reached, then $\Delta z \sim 0.4$.
Assuming $z_b \sim 1$, we obtain $w \approx 10$.
We check that the exact choice of $w$ does not affect the conclusions of our work.

In addition to the BPL model, we investigate two other parametrizations.
The single power law (SPL) model takes the following form:
\begin{equation}\label{eq:host_model_1}
  \mathrm{DM}^{\rm SPL}(z) = \mathrm{DM}_0^{\rm SPL}\,(1+z)^{\alpha}.
\end{equation}
This is the special case of $\alpha= \alpha_1 = \alpha_2$ in equation~(\ref{eq:host_model_2}).
This parametrization is the same as the one used in \citet{Zhang_2020_host, Mo_2023_host, Acharya_2025_host, BernalesCortes_2025_host} and \citet{MasRibas_2026_host}.
Note that the listed works usually quote rest-frame slopes, which are larger by one compared to the observed host slopes.

To compare to the model that is currently most often used in the FRB literature, we also include a non-evolving (NE) model in our analysis which is defined by setting $\alpha$ equal to $-1$ and fixing the amplitude $\mathrm{DM}_0^{\rm NE}$ to the simulated value at $z=0$.
This simplest model corresponds to the case where the rest-frame dispersion measure does not evolve with redshift.

In Table \ref{tab:best_fit_values} we show in the middle columns the best-fit values for our newly introduced BPL model defined by equation~(\ref{eq:host_model_2}).
For all BPL fits we require that at least two sampled redshifts lie above the peak of the broken power law, so that the post-break slope $\alpha_{2}$ is constrained by more than a single point.
This rule sets the fitting range to $0\le z\le3$ for TNG and Illustris.
For Simba, whose peak locations lie higher, we optimize across $0\le z\le4$.
In addition, for Simba, only the highest sampled redshifts constrain the post-break slope.
Hence, the values of $\alpha_{2}$ should not be interpreted as well-measured slopes, but treated with caution.

In the three rightmost columns, we show the best-fit values for the simpler SPL model defined by equation~(\ref{eq:host_model_1}).
Based on the location of the break redshift, the best fit was evaluated over $z\le 1$ for TNG and Illustris and $z\le2$ for Simba.

We show the corresponding fits of all three models to the data in Figure \ref{fig:8_host_best_fit_evolution}.
From Table \ref{tab:best_fit_values} and Figure \ref{fig:8_host_best_fit_evolution}, we infer a general trend across all three simulation suites.
The observed host dispersion measures first increase with redshift and then start to decrease at around the break redshifts of about $0.6$--$1$ for TNG, $0.8$--$1.3$ for Illustris, and $2.6$--$3.4$ for Simba.
The evolution of the distribution width is similar to or shallower than the median evolution.
In the case of TNG, we see a subtle decrease in the width as a function of redshift, with a slope of $-0.2$ to $-0.3$.

The slope $\alpha_1$ at low redshifts varies with feedback strength. 
While $\rm DM_{\rm host}$ increases only slowly with redshift in TNG, the increase is much steeper in Simba and Illustris.
This can be understood in terms of how much gas feedback removes from halos over time.
At $z=2$, the three simulations predict similar median host DMs, ranging from about $93$ to $130\,\uDM$ and thus differing by only a factor of $\sim 1.4$.
By $z=0$, however, this difference has grown to a factor of about five.
As feedback becomes more effective at removing gas from halos in Simba and Illustris, their host DMs decrease more rapidly than in TNG, where a larger fraction of the gas remains within halos.

In Figure \ref{fig:8_host_best_fit_evolution} we see that the simplified SPL model with a single slope $\alpha$ does a good job of describing the dispersion measures below $z = 1$ for TNG and Illustris, and below $z = 2$ for Simba.
For the current redshift distribution of localized FRBs, this implies that, to first order, the single-slope model, together with an assumed functional form for the PDF, is sufficient to model the observed host DM distribution.

Our findings contradict the common assumption of a constant rest-frame host DM, which imposes an observer-frame slope of $-1$.
This decline is inconsistent with all three simulations.
Therefore, for FRB cosmology, we suggest replacing the fixed host term with an evolving one.
Otherwise, the inferred cosmological parameters from the cosmic or host contribution, as well as the DM-based redshift estimates for non-localized bursts, can be biased.

Finally we note that the parameters in Table~\ref{tab:best_fit_values} can be used directly as priors in current redshift-DM frameworks, with the single power law (SPL) model sufficient for the present redshift range.
The broken power law (BPL) model will be required once bursts beyond $z\sim1$ start to become significant.

\raggedbottom
\begin{deluxetable*}{cc|cccc|ccc}[t]
\tablecaption{Best-fit parameters of the host dispersion measure evolution. \label{tab:best_fit_values}}
\tablehead{
\multicolumn{2}{c}{} & \multicolumn{4}{c}{Broken power law} & \multicolumn{3}{c}{Single power law} \\
\colhead{} & \colhead{Simulation} &
\colhead{$\mathrm{DM}_{0}^{\rm BPL}$} ($\uDM$) & \colhead{$\alpha_{1}$} &
\colhead{$\alpha_{2}$} & \colhead{$z_{b}$} &
\colhead{$\mathrm{DM}_{0}^{\rm SPL}$} ($\uDM$) & \colhead{$\alpha$} & \colhead{$z_{\rm max}$}
}
\startdata
\multirow{6}{*}{\rotatebox[origin=c]{90}{median}}
 & TNG-young       & 137.6 & $ 0.2$ & $-0.6$ & 0.8 & 140.8 & $ 0.1$ & 1.0 \\
 & TNG-old         &  98.2 & $ 0.5$ & $-0.5$ & 1.0 &  99.8 & $ 0.4$ & 1.0 \\
 & Illustris-young &  41.8 & $ 1.6$ & $-0.5$ & 1.2 &  42.2 & $ 1.5$ & 1.0 \\
 & Illustris-old   &  40.8 & $ 1.5$ & $-0.4$ & 1.3 &  41.1 & $ 1.4$ & 1.0 \\
 & Simba-young     &  29.3 & $ 1.3$ & $-4.2$ & 2.7 &  29.6 & $ 1.2$ & 2.0 \\
 & Simba-old       &  23.2 & $ 1.3$ & $-3.9$ & 2.6 &  23.4 & $ 1.3$ & 2.0 \\
\hline
\multirow{6}{*}{\rotatebox[origin=c]{90}{width}}
 & TNG-young       & 126.1 & $-0.2$ & $-0.7$ & 0.6 & 128.1 & $-0.3$ & 1.0 \\
 & TNG-old         & 142.3 & $-0.3$ & $-0.7$ & 0.7 & 143.9 & $-0.4$ & 1.0 \\
 & Illustris-young &  42.7 & $ 1.6$ & $-0.3$ & 0.8 &  45.3 & $ 1.3$ & 1.0 \\
 & Illustris-old   &  54.7 & $ 0.9$ & $-0.4$ & 1.2 &  55.2 & $ 0.8$ & 1.0 \\
 & Simba-young     &  23.1 & $ 1.2$ & $-2.2$ & 2.8 &  23.3 & $ 1.2$ & 2.0 \\
 & Simba-old       &  46.6 & $ 0.6$ & $-4.8$ & 3.4 &  46.6 & $ 0.6$ & 2.0 \\
\enddata
\tablecomments{We show in the middle columns the best-fit values for our newly introduced BPL model defined by equation~(\ref{eq:host_model_2}).
The parameters are optimized across $0\le z\le3$ for TNG and Illustris, and over $0\le z\le4$ for Simba (see Section \ref{subsec:host_evolution} for details).
In the three rightmost columns, we show the best-fit values for the simpler SPL model, defined by equation~(\ref{eq:host_model_1}).
Based on the location of the break redshift, the best fit was evaluated over $z\le z_{\rm max}$, which corresponds to $z\le 1$ for TNG and Illustris and $z\le2$ for Simba.
For Simba, we note that since only the highest sampled redshifts constrain the post-break slope, the values of $\alpha_{2}$ should be interpreted with caution.}
\end{deluxetable*}
\raggedbottom

\section{Comparison to Observations}\label{sec:comp_observations}

\subsection{Observational FRB Sample}\label{subsec:obs}

In recent years, the number of localized FRBs has grown rapidly, driven by observations with telescopes such as ASKAP \citep{McConnell_2016_ASKAP, Shannon_2025}, CHIME \citep{CHIME_2021, Chime_2025}, the DSA \citep{Law_2024_DSA110}, MeerKAT \citep{Caleb_2023_MeerKAT}, the VLA \citep{Law_2018_realfast}, Arecibo \citep{Arecibo_FRB_Spitler_2014}, Parkes \citep{Keith_2010_Parkes}, and FAST \citep{Niu_2022_FAST}.
More than $100$ bursts have now been associated with a host galaxy, allowing their redshifts to be measured independently of the observed DM.

In this work, we compile a catalog of $161$ localized FRBs, which we present in the Appendix (see Table \ref{tab:frb_catalog}).
For each source, we provide the redshift, dispersion measure, position on the sky, and the detection telescope.

We model the disk and the halo of the Milky Way (MW) separately.
For the disk, we use the model of \citet{Ocker_2026}, the successor to the model of \citet{Cordes_2002, Cordes_2003}.
For the halo, we adopt the model of \citet{Lucchini_2026}, which is derived from hydrodynamical zoom-in simulations of Milky Way-like galaxies \citep{Lucchini_2026_b}.
The mean DM contribution from the halo is about $40\,\uDM$.
We remove all FRBs from our final selection whose observed DM is smaller than the total modeled MW contribution.

To further reduce the impact of uncertainties in the MW DM on our results, we apply a Galactic latitude cut of $|b|\geq10^\circ$ to remove sources with a large contribution from the MW disk.
We also exclude all sources with redshifts below $z = 0.02$, since at these low redshifts, the MW contribution still accounts for a substantial fraction of the observed DM.

In addition, we apply three further cuts based on the host association and redshift measurements.
First, we exclude all FRBs from our sample for which the host search or selection was constrained by a DM-based upper limit on the redshift.
Second, FRBs for which only a photometric redshift is available are not included.
Third, we remove FRBs with a host association probability of \(P_{\rm host}<0.8\) or for which the localization paper identifies only a most probable host.
This leaves us with a final sample of $128$ FRBs.
Unless stated otherwise, DM hereafter refers to the observed DM after subtracting the Milky Way contribution.

\begin{figure*}[]
    \centering
    \includegraphics[width=1.0\textwidth]{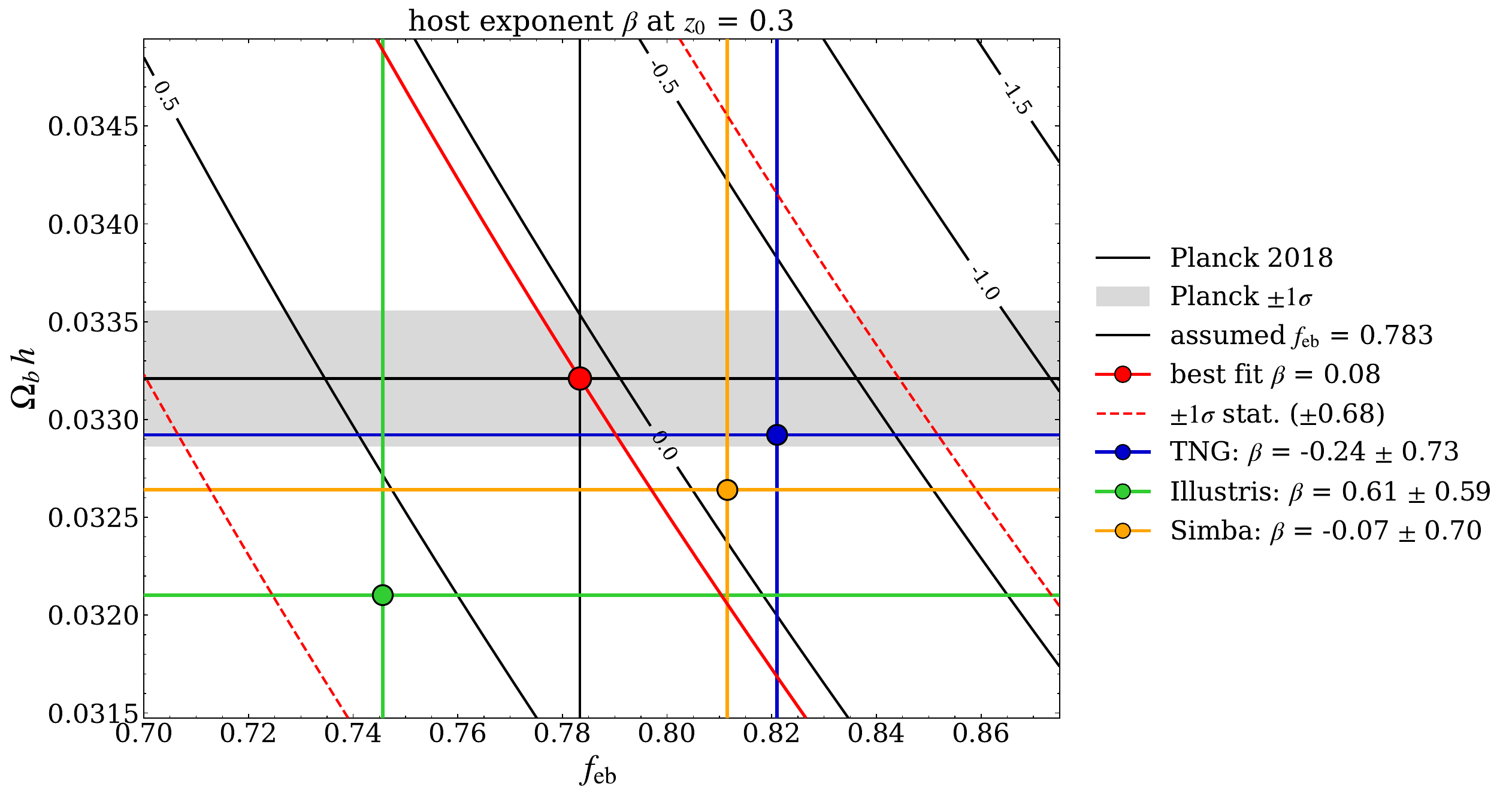}
    \caption{\textbf{Uncertainties in the measured host evolution using observed FRBs.}
    We show the exponent $\beta$ of the mean host DM evolution, inferred from the observed FRB sample discussed in Section \ref{subsec:obs}, as a function of the assumed $f_{eb}$ and $\Omega_b h$.
    The red solid line marks the best-fit value $\beta=0.08$ and the red dashed lines its $\pm1\sigma$ statistical uncertainty of $\pm0.68$.
    The black diagonal lines indicate contours of different $\beta$ values.
    The black horizontal line and the grey band show the Planck 2018 value of $\Omega_b h$ \citep{Planck_2018} and its $\pm1\sigma$ range.
    The colored vertical and horizontal lines show $f_{eb}(z_0)$ and $\Omega_b h$ as measured in or adopted by TNG (blue), Illustris (green) and Simba (orange).
    The black vertical line marks the adopted $f_{eb}=0.783$.
    \label{fig:9_host_beta_measurement}}
\end{figure*}

\subsection{A Simple Analytic Model}\label{subsec:anlytic_model}

In this section we present a simple analytic model for measuring the evolution of the host DM component.
The major limitations of this measurement will be pointed out during the derivation of the model.

We have seen that both the host median and percentile width are evolving as a function of redshift.
In the context of the width, we note that the variance of the foreground cosmic web differs between feedback models by an amount comparable to the host width over the currently observed redshift range.
In fact, as we discuss in our accompanying work \citep{Konietzka_2026b}, towards higher redshifts the extragalactic variance is increasingly dominated by the cosmic web, in particular by crossings of foreground halos.
This means that measuring the width evolution requires a detailed understanding of the variance evolution of the cosmic web, which is strongly affected by the underlying baryonic model.
With the currently available sample size, fitting the evolution of the host together with the cosmic DM variance introduces too many degenerate parameters.

Therefore, in this work, we focus on the mean evolution. 
In general, we write the total extragalactic mean DM in the following form:
\begin{equation}\label{eq:DM_decomposition}
  \left<\mathrm{DM}\right>\!(z) = \left<\mathrm{DM}_{\rm cos}\right>\!(z) + \left<\mathrm{DM}_{\rm host}\right>\!(z),
\end{equation}
where $\left<\mathrm{DM}_{\rm cos}\right>\!(z)$ and $\left<\mathrm{DM}_{\rm host}\right>\!(z)$ are the mean evolutions arising from the cosmic web and host, respectively.

Next, we assume that the mean host component in equation~(\ref{eq:DM_decomposition}) 
evolves as a single power law in $(1+z)$ with some specific amplitude and slope, similarly to the SPL model defined and analyzed in Section \ref{subsec:host_evolution}.
In principle, the observed host DM can also include an additional component, such as a circumburst medium around the progenitor of the FRB, that we do not resolve in the simulations studied here.
We assume that such an additional component also follows a single power law in \mbox{$(1+z)$}, such that the mean host DM consists of subcomponents whose evolutions are specified through slopes $\beta_i$ and amplitudes $\mu_{h,i}$.
This gives
\begin{equation}\label{eq:DM_host_decom}
 \left<\mathrm{DM}_{\rm host}\right>\!(z) = \sum_i \mu_{h,i}\,(1+z)^{\beta_i} \approx \mu_h\,(1+z)^\beta,
\end{equation}
where we define the amplitude $\mu_h = \sum_i \mu_{h,i}$ and the averaged slope $\beta$ through the first-order Taylor expansion of the sum around $z=0$ as 
\begin{equation}\label{eq:DM_decomp_single_comp}
 \beta = \mu_h^{-1}\sum_i \mu_{h,i}\,\beta_i = \frac{\sum_i \mu_{h,i}\,\beta_i}{\sum_i \mu_{h,i}}.
\end{equation}
This implies that $\mu_h$ and $\beta$ encode the dispersion measure from the host galaxy and halo, as well as additional terms like the circumburst medium.

When comparing our measurement of the host DM evolution with simulations, we should keep in mind that we assume the simulations to account for all sources of DM associated with the FRB host.
If an additional small-scale DM component evolves more rapidly with redshift than the galactic host contribution, it would increase the inferred effective slope $\beta$, whereas a more weakly evolving component would decrease it.
Based on previous studies of the gas density evolution within galaxies on scales below the resolution limit of our simulations, we expect the slopes $\beta_i$ of these additional components to be similar to or slightly larger than the slope of the large-scale host contribution \citep{Orr_2024_host}.
Following from equation~(\ref{eq:DM_decomp_single_comp}) we therefore expect that an additional small-scale DM component is unlikely to affect our conclusions regarding the host DM evolution.

By Taylor expanding equation (\ref{eq:DM_decomposition}) around the mean redshift of our observed sample, $z_0$, we find:
\begin{align}
  \left<\mathrm{DM}\right>\!(z) &= I_0(z_0) + \mu_h\,(1+z_0)^\beta \nonumber\\
  &\quad + (I_1(z_0) + \mu_h\,\beta\,(1+z_0)^{\beta-1})\,(z-z_0)\nonumber\\
  &\quad + \mathcal{O}((z-z_0)^2),
\end{align}
where we define $I_n(z)$ as
\begin{equation}\label{eq:I_integral}
I_n(z) = \mathcal{A}\,\partial^{(n)}_z \left(\int_0^z \, \frac{(1+z)\, \Omega_b \, H_0 \, f_{eb}(z)} {\sqrt{\Omega_\Lambda + \Omega_m (1+z)^3}}\,dz\right),
\end{equation}
with the constant $\mathcal{A} = 3\,c\:(8\,\pi\,G\,m_p)^{-1}$.
The function $f_{eb}(z)$ denotes the ratio of the number of dispersive electrons to the total number of baryons.
In other words, $f_{eb}(z)$ is the ratio of the mean dispersive electron density $\left<n_e\right>\!(z)$ to the baryon density $\rho_b(z)$, i.e., $f_{eb}(z) = \left<n_e\right>\!(z)\,\rho_b(z)^{-1}\,m_p$ \citep[see also][]{Konietzka_2025}.
We can then infer $\beta$ from the zeroth and first order Taylor coefficients, $\left<\mathrm{DM}\right>_0$ and $\left<\mathrm{DM}\right>_1$, respectively, using
\begin{equation}
  \beta \approx \frac{(\left<\mathrm{DM}\right>_1 - I_1(z_0))\,(1+z_0)}{(\left<\mathrm{DM}\right>_0 - I_0(z_0))}.
\end{equation}

We test our method for inferring $\beta$ using mock observations generated from each of the three simulations (TNG, Simba, and Illustris) and successfully recover the underlying value of $\beta$ in all three cases.

We note that we employ the parameter $\beta$ for mean host evolution.
For the median evolution we use the parameter $\alpha$.
This distinction is necessary as the evolution of the mean is a combination of the evolutions of the median and the percentile width.
In general the mean parameter $\beta$ is not equal to, but can be derived from the median parameter $\alpha$ together with the width and a functional form for the PDF.

\subsection{Measuring the Slope}\label{subsec:measurement}

For our current observed FRB sample (see Section \ref{subsec:obs}) we find a mean redshift of $z_0\approx0.3$. 
Fitting the mean DM to second order around $z_0 = 0.3$, we obtain $\left<\mathrm{DM}\right>_0 = 443 \pm 17\,\mathrm{pc\,cm^{-3}}$ and $\left<\mathrm{DM}\right>_1 = 980 \pm 86\,\mathrm{pc\,cm^{-3}}$.
The second-order coefficient is $46 \pm 48\,\mathrm{pc\,cm^{-3}}$.
We test that including a third-order term in the expansion does not affect our results.

Since $I_0$ and $I_1$ are both proportional\footnote{This assumes that the evolution of $f_{eb}$ as a function of redshift is comparatively small.} to $f_{eb}(z_0)\,\Omega_b h$, only this product enters the inference of $\beta$.
For $\Omega_b h$ we adopt the Planck 2018 values $\Omega_b h^2 = 0.02237 \pm 0.00015$ and $h = 0.6736 \pm 0.0054$ \citep{Planck_2018}, which give $\Omega_b h = 0.03321 \pm 0.00035$.
Furthermore, we use $\Omega_m = 0.315$ and $\Omega_\Lambda = 1 - \Omega_m$.
For $f_{eb}$ we observe that the range spanned by the simulations is much larger than the uncertainty on $\Omega_b\,h$.
At $z_0$, Illustris and TNG give $f_{eb} = 0.746$ and $0.821$, respectively.
We adopt for $f_{eb}$ the intermediate value between the two simulations, $f_{eb}(z_0) = 0.783$.
With these numbers, we obtain the following best-fit value:
\begin{equation}
  \beta = 0.08 \pm 0.68,
\end{equation}
where the statistical uncertainty is derived from the covariance of $\left<\mathrm{DM}\right>_0$ and $\left<\mathrm{DM}\right>_1$.

We show our results as a function of $\Omega_b\,h$ and the fraction of dispersive electrons $f_{eb}$ obtained at redshift $z_0 = 0.3$ in Figure \ref{fig:9_host_beta_measurement}.
We see that the uncertainty on $f_{eb}$, which incorporates the underlying baryonic feedback implementation and UV background of a simulation, has the biggest impact on the resulting slope parameter. 
This systematic uncertainty is discussed in Section \ref{subsec:obs_discussion}.

We recall that in our parametrization, $\beta=-1$ corresponds to a non-evolving rest-frame host contribution, whereas larger values imply increasingly strong positive host evolution.
The fiducial result therefore favors a host evolution, albeit with large statistical uncertainties.

A recent measurement of the host DM slope is presented in \citet{MasRibas_2026_host}.
Here we compare our measurement to the analysis of \citet{MasRibas_2026_host}, who adopts the \texttt{zDM} framework and its fiducial parameter choices \citep{James_2022_zDM,Hoffmann_2025}. 
In this model, the effective dispersive-electron fraction is given by $f_{eb}(z_0)\simeq0.739$ \citep{James_2022}. 
With the Planck 2018 value of $\Omega_b h$ we obtain \mbox{$\beta = 0.47 \pm 0.61$}.
The best fit of \citet{MasRibas_2026_host} corresponds to \mbox{$\beta = 0.62^{+1.48}_{-1.57}$}.
This is in excellent agreement with our value for the same $f_{eb}$, and consistent within $1\sigma$ with our main result, $\beta = 0.08$.
For the same assumed $f_{eb}$, our statistical uncertainty is about a factor of $2.5$ smaller.
A key methodological difference is that our local Taylor-expansion approach extracts the host evolution directly from the mean DM--redshift relation around $z_0=0.3$, without requiring a fit of the full FRB population model.

\subsection{Comparison to Simulations}\label{subsec:comp_simulation}

For a direct comparison between the simulations and the observational constraint, which probes the mean DM--redshift relation, we need to consider the evolution of the mean rather than the median of the simulated host DM distributions.
At the pivot redshift $z_0=0.3$, the simulated mean host DMs evolve with slopes $\beta=(-0.12,-0.19)$ for TNG, $(1.38,0.99)$ for Illustris, and $(1.22,0.54)$ for Simba, where the two values correspond to the young and old progenitor populations, respectively.

When deriving the observational constraints, we adopt the values of $\Omega_b\,h$ and $f_{eb}$ of the respective simulation.
The resulting observational constraints on $\beta$ are $-0.24 \pm 0.73$ for TNG, $-0.07 \pm 0.70$ for Simba, and $0.61 \pm 0.59$ for Illustris.
The observationally inferred slopes exhibit a similar trend to those predicted by the simulations: while TNG yields the shallowest slope, steeper slopes are obtained for Illustris and Simba.

Within the current observational uncertainties, however, all three simulation models are consistent with the data in terms of the slope $\beta$, and we cannot yet distinguish between them.
A comparison between observations and simulations in terms of the median and width of the host DM is provided in our accompanying paper \citep{Konietzka_2026b}, where we consider both the host and cosmic DM components together.

\subsection{Discussion}\label{subsec:obs_discussion}

We note that the comparison between observations and simulations above assumes that the simulated host contribution captures the full amount of dispersion measure attributed to the host in the observational analysis.
As discussed in Section \ref{subsec:anlytic_model}, an additional small-scale contribution from a circumburst or local ISM component can lead to a shift in $\beta$.

A much larger systematic uncertainty of our analysis is the value of the fraction of dispersive electrons, $f_{eb}$.
For our measurement of the slope of the host DM we adopt the value midway between TNG and Illustris.
These two simulations mark the extremes of the runs used here, with $f_{eb} = 0.821$ and $0.746$ at the pivot redshift, so that $f_{eb} = 0.783 \pm 0.038$.
As Figure \ref{fig:9_host_beta_measurement} shows, this range corresponds to a systematic uncertainty of $^{+0.34}_{-0.40}$ in $\beta$, where the lower $f_{eb}$ of Illustris gives the higher $\beta$.
This is comparable to the statistical uncertainty, and it is the main reason why the slopes inferred with the parameters from the individual simulations in Section \ref{subsec:comp_simulation} differ.

The uncertainty of $f_{eb}$ can also be viewed in the light of the stellar initial mass function (IMF).
In general, $f_{eb}$ corresponds to the cosmic electron budget after subtracting the baryons locked in stars, stellar remnants, and cold gas. 
The IMF then enters this budget through the stellar mass density.
Following \citet{Macquart_2020} and \citet{James_2022}, we obtain $f_{eb}(z_0)=0.739$ from the stellar mass density of \citet{Madau_2014} using a Salpeter IMF \citep{Salpeter_1955}.
In contrast, if one starts from a Chabrier IMF \citep{Chabrier_2003}, the inferred stellar mass density is lowered by a factor of $0.61$ \citep{Madau_2014}, such that the fraction of dispersive electrons rises to $f_{eb}(z_0) = 0.792$.
This corresponds to a shift of about $0.5$ in $\beta$.

We note that TNG, Illustris, and Simba all assume a Chabrier IMF, so the differences in $f_{eb}$ between the simulations are driven by the discrepancies in their underlying baryonic feedback and UV background implementations.
Changing the IMF as well leads to an additional shift of $f_{eb}$ between the three suites.

In contrast to $f_{eb}$, the choice of the Milky Way halo model has little effect. 
To test this we replace the model by \citet{Lucchini_2026} with the model of \citet{YT_2020}.
We also assume a constant DM halo contribution for each sightline, varied between $0$ and $70\,\uDM$. 
In both cases, we find a variation of $\beta$ that is on the order of $0.02$.
The reason for this is that a shift of the MW DM contribution is absorbed in the zeroth-order Taylor coefficient $\left<\mathrm{DM}\right>_0$.

The discussion above implies that a tighter constraint on $\beta$ requires both a larger sample of localized FRBs and a better understanding of the amount of baryons that do not contribute to cosmic dispersion.
Upcoming facilities are expected to localize thousands of FRBs.
This will reduce the statistical uncertainty on $\beta$ and make the redshift evolution of the host DM a direct test of galaxy formation models.

\section{Conclusions}\label{sec:conclusions}

In this work, we investigate the distribution of fast radio burst (FRB) host DMs and its redshift evolution.
Our conclusions are summarized below.
We also refer the reader to the conclusions in \citet{Konietzka_2026b} for a detailed summary of the combination of the host DM with the cosmic DM to test for baryonic feedback.

\begin{enumerate}[leftmargin=*, labelindent=0pt]

\item Both the median and the width of the host DM distribution follow a broken power law evolution with redshift.
Below $z \simeq 1$, the signal is rising with redshift, exhibiting a single slope in all three simulations. This is the opposite behavior to the model adopted in most observational studies, in which the rest-frame contribution is held constant and the observed one therefore falls as $(1+z)^{-1}$.

\item Stronger feedback evacuates more baryons from halos, resulting in a steeper evolution and lower amplitudes.
We find median host DMs at \mbox{$z=0$} of $99$--$140$, $41$--$44$, and $25$--$29\,\mathrm{pc\,cm^{-3}}$ for TNG, Illustris, and Simba.
The corresponding median slopes at $z\lesssim1$ are $0.1$--$0.4$, $1.4$--$1.5$, and $1.2$--$1.3$.

\item The host DMs probe halos of $10^{11}$ to $10^{12.5}\MS$ for young progenitors and $10^{11}$ to $10^{14}\MS$ for old progenitors.

\item The host DM distribution is largely insensitive to the assumed FRB progenitor population in Illustris and modestly affected in TNG, whereas in Simba, tracing older stellar populations yields a substantially more extended high-DM tail.

\item The star formation rate of the host galaxy provides a good approximation for its DM.
We find a power law increase of the simulated DM with the star formation rate.
    
\item We constrain the host evolution directly from localized FRBs, finding a slope $\beta = 0.08 \pm 0.68$ in the observer frame at redshift $0.3$ which corresponds to $1.08$ in the FRB rest frame.
This assumes a fixed cosmic fraction of dispersive electrons, whose uncertainty shifts $\beta$ by $^{+0.34}_{-0.40}$.

\end{enumerate}

With more localized FRBs in hand, the statistical uncertainty on the host evolution will decrease, such that not only the slope around a single pivot redshift but also the full redshift dependence will become measurable.
At the same time, a better model of the ratio of dispersive electrons to the total number of baryons, $f_{eb}$, is required. 
Currently, the uncertainty in the electron fraction alone shifts the inferred evolution by an amount comparable to the differences between the feedback models.
Together, these improvements will enable us to compare the full redshift evolution of the observed host DM with simulations, opening a new view on the gas content of halos across cosmic time and the processes that drive galaxy evolution.

\section*{Data and Code Availability}\label{sec:data_access}
The data and code used to derive the results presented in this work are available upon reasonable request.

\section*{Acknowledgements}

The analysis presented in this paper was performed on the FASRC Cannon cluster supported by the FAS Division of Science Research Computing Group at \mbox{Harvard University}.
Support for VS and OZ was provided by Harvard University through the Institute for Theory and Computation Fellowship.
DJE's contributions were supported by U.S. Department of Energy grant DE-SC0007881 and as a Simons Foundation Investigator.
LH and VS acknowledge support from the Simons Foundation through the Learning the Universe Project.
We would like to thank Kenzie Nimmo for providing comments on the manuscript.

We acknowledge the use of ChatGPT (OpenAI), Claude (Anthropic), Perplexity (Perplexity AI), DeepL Write, and DeepL Translate (DeepL SE) for assistance in editing this manuscript, translation support, and in generating analysis scripts and code snippets.

Furthermore, this work was aided by the following software packages: \textsc{numpy} \citep{numpy_ndarray, numpy_Harris_2020}, \textsc{scipy} \citep{scipy_Virtanen_2020}, \textsc{matplotlib} \citep{Hunter_matplotlib}, \textsc{numba} \citep{Lam_Numba}, \textsc{healpy} \citep{Gorski_2005_healpy, Zonca2019_healpy}, \textsc{astropy} \citep{Astropy_2013, Astropy_2018, Astropy_2022}, \textsc{tqdm} (\href{https://tqdm.github.io/}{https://tqdm.github.io/}), and \textsc{h5py} (\href{http://www.h5py.org/}{http://www.h5py.org/}).


\begin{appendix}

\section{Catalog of Localized FRBs}\label{sec:catalog}

\begingroup
\setlength{\tabcolsep}{4pt}
\pagestyle{empty}
\onecolumngrid
 
\begin{longtable}{@{}ccccccc@{}}

\caption{Catalog of localized FRBs compiled in this work.}\label{tab:frb_catalog}\\
\toprule

Name & $z$ & DM$_{\mathrm{obs}}$ & RA & Dec & Telescope & Reference \\
     &     & (pc\,cm$^{-3}$) & (deg) & (deg) &  &  \\
\midrule
\endfirsthead
 
\multicolumn{7}{@{}l}{\tablename~\thetable{} --- \emph{continued from previous page}}\\
\toprule
Name & $z$ & DM$_{\mathrm{obs}}$ & RA & Dec & Telescope & Reference \\
     &     & (pc\,cm$^{-3}$) & (deg) & (deg) &  &  \\
\midrule
\endhead
 
\midrule
\multicolumn{7}{r@{}}{\emph{continued on next page}}\\
\endfoot

\bottomrule

\endlastfoot

20121102A\chg{\tnm{*,a}} & \chg{0.1927} & 558.1 & 82.995 & 33.148 & \arecibo & \citet{Chatterjee_2017, Tendulkar_2017} \\
20171020A\chg{\tnm{*,b,c,d}} & \chg{0.0087} & 114.1 & 333.633 & $-$19.815 & \askap & \citet{Shannon_2018, Lee-Waddell_2023} \\
20180301A\chg{\tnm{*,e}} & 0.3304 & \chg{536} & 93.227 & 4.671 & \parkes & \citet{Bhandari_2022} \\
20180814A\chg{\tnm{*,c,d,f}} & \chg{0.0684} & 189.4 & 65.683 & 73.664 & \chime & \citet{Michilli_2023} \\
20180916B\chg{\tnm{*,a}} & 0.0337 & 348.76 & 29.503 & 65.717 & \chime & \citet{Marcote_2020} \\
20180924B & 0.3214 & 362.4 & 326.105 & $-$40.900 & \askap & \citet{Shannon_2025} \\
20181030A\chg{\tnm{*,b,c,d,f}} & \chg{0.0039} & 103.5 & 158.584 & 73.751 & \chime & \citet{Bhardwaj_2021} \\
20181112A & 0.4755 & 589.0 & 327.348 & $-$52.971 & \askap & \citet{Shannon_2025} \\
20181220A\chg{\tnm{*,c,d}} & \chg{0.0275} & 209.4 & 348.717 & 48.340 & \chime & \citet{Bhardwaj_2024} \\
20181223C\chg{\tnm{*,c,d}} & \chg{0.0302} & 112.5 & 180.929 & 27.553 & \chime & \citet{Bhardwaj_2024} \\
20190102C & 0.2912 & 364.5 & 322.416 & $-$79.476 & \askap & \citet{Shannon_2025} \\
20190110C\chg{\tnm{*,c,d,f}} & \chg{0.1224} & \chg{221.92} & \chg{249.33} & \chg{41.445} & \chime & \chg{\citet{Ibik_2024, Chime_2023}} \\
\chg{20190417A\tnm{+}} & \chg{0.1282} & \chg{1378.9} & \chg{294.775} & \chg{59.327} & \chg{\chime} & \chg{\citet{Moroianu_2026}} \\
20190418A\chg{\tnm{*,c,d}} & \chg{0.0713} & 184.5 & 65.817 & 16.067 & \chime & \citet{Bhardwaj_2024} \\
20190425A\chg{\tnm{*,c,d}} & \chg{0.0312} & 128.2 & 255.675 & 21.576 & \chime & \citet{Bhardwaj_2024} \\
20190520B\chg{\tnm{+}} & \chg{0.241} & 1204.7 & 240.518 & $-$11.288 & \fast & \citet{Niu_2022_FAST} \\
20190523A & \chg{0.66} & 760.8 & 207.065 & 72.470 & \dsa & \citet{Ravi_2019} \\
20190608B & 0.1178 & 339.5 & 334.020 & $-$7.898 & \askap & \citet{Shannon_2025} \\
20190611B & 0.3778 & 322.2 & 320.746 & $-$79.398 & \askap & \citet{Shannon_2025} \\
20190614D\chg{\tnm{*,g}} & 0.6 & 959.2 & 65.076 & 73.707 & \vla & \citet{Law_2020} \\
20190711A & 0.522 & 594.6 & 329.417 & $-$80.358 & \askap & \citet{Shannon_2025} \\
20190714A & 0.2365 & 504.7 & 183.980 & $-$13.021 & \askap & \citet{Shannon_2025} \\
20191001A & 0.234 & 506.92 & 323.352 & $-$54.748 & \askap & \citet{Shannon_2025} \\
20191228A & 0.2432 & 297.5 & 344.431 & $-$29.594 & \askap & \citet{Shannon_2025} \\
20200120E\chg{\tnm{*,b,h}} & 0.0008 & \chg{87.82} & 149.478 & 68.817 & \chime & \citet{Bhardwaj_2021_b, Kirsten_2022_globcluster} \\
20200223B\chg{\tnm{*,c,d}} & \chg{0.0602} & \chg{202.27} & \chg{8.265} & 28.831 & \chime & \chg{\citet{Ibik_2024, Chime_2023}} \\
20200430A & 0.1608 & 380.1 & 229.706 & 12.376 & \askap & \citet{Shannon_2025} \\
20200723B\chg{\tnm{*,b,d}} & 0.0085 & 243.99 & 190.158 & $-$5.135 & \chime & \citet{Shin_2025} \\
20200906A & 0.3688 & 577.8 & 53.496 & $-$14.083 & \askap & \citet{Shannon_2025} \\
20201123A\chg{\tnm{*,d,e}} & 0.0507 & 433.55 & \chg{263.67} & \chg{$-$50.76} & \meerkat & \citet{Rajwade_2022} \\
20201124A\chg{\tnm{*,e}} & \chg{0.098} & 412.0 & 77.015 & 26.061 & \chime & \citet{Nimmo_2022} \\
20210117A & 0.2145 & \chg{730} & 339.979 & $-$16.151 & \askap & \citet{Shannon_2025} \\
20210320C & 0.2797 & 384.8 & 204.459 & $-$16.123 & \askap & \citet{Shannon_2025} \\
20210405I\chg{\tnm{*,a}} & \chg{0.0656} & 565.17 & 255.340 & $-$49.545 & \meerkat & \citet{Driessen_2024} \\
20210410D & 0.1415 & 571.16 & 326.086 & $-$79.318 & \meerkat & \citet{Caleb_2023_MeerKAT} \\
20210603A & 0.1772 & \chg{500.15} & 10.274 & 21.226 & \chime & \citet{Cassanelli_2024} \\
20210807D & 0.1293 & 251.9 & 299.221 & $-$0.762 & \askap & \citet{Shannon_2025} \\
20211127I & 0.0469 & 234.83 & 199.809 & $-$18.838 & \askap & \citet{Shannon_2025} \\
20211203C & 0.3439 & 636.2 & 204.563 & $-$31.380 & \askap & \citet{Shannon_2025} \\
20211212A & 0.0707 & \chg{206} & 157.351 & 1.360 & \askap & \citet{Shannon_2025} \\
20220105A & 0.2785 & \chg{583} & 208.803 & 22.466 & \askap & \citet{Shannon_2025} \\
20220204A\chg{\tnm{i}} & \chg{0.4012} & \chg{612.20} & 274.226 & 69.723 & \dsa & \citet{Sharma_2024, Connor_2025} \\
20220207C\chg{\tnm{i}} & \chg{0.0433} & 262.38 & 310.200 & 72.882 & \dsa & \citet{Sharma_2024, Law_2024_DSA110} \\
20220208A\chg{\tnm{*,f}} & 0.351 & \chg{437.00} & 322.575 & 70.041 & \dsa & \citet{Sharma_2024, Connor_2025} \\
20220222C & 0.853 & 1071.2 & 203.905 & $-$28.027 & \meerkat & \citet{Pastor-Marazuela_2026} \\
20220224C & 0.6271 & 1140.2 & 166.678 & $-$22.940 & \meerkat & \citet{Pastor-Marazuela_2026} \\
20220307B\chg{\tnm{i}} & 0.2481 & 499.27 & 350.875 & 72.192 & \dsa & \citet{Sharma_2024, Law_2024_DSA110} \\
20220310F\chg{\tnm{i}} & 0.478 & 462.24 & 134.721 & 73.491 & \dsa & \citet{Sharma_2024, Law_2024_DSA110} \\
20220319D\chg{\tnm{*,b,e,i,j}} & 0.0112 & 110.98 & 32.178 & 71.035 & \dsa & \citet{Sharma_2024, Law_2024_DSA110} \\
20220330D\chg{\tnm{*,f}} & 0.3714 & \chg{468.10} & 163.751 & 70.351 & \dsa & \citet{Sharma_2024, Connor_2025} \\
20220418A\chg{\tnm{i}} & \chg{0.6214} & 623.25 & 219.106 & 70.096 & \dsa & \citet{Sharma_2024, Law_2024_DSA110} \\
20220501C & 0.381 & 449.5 & 352.379 & $-$32.491 & \askap & \citet{Shannon_2025} \\
20220506D\chg{\tnm{i}} & 0.3004 & 396.97 & 318.045 & 72.827 & \dsa & \citet{Sharma_2024, Law_2024_DSA110} \\
20220509G & 0.0894 & 269.53 & 282.670 & 70.244 & \dsa & \citet{Sharma_2024, Law_2024_DSA110} \\
20220529 & 0.1839 & 249.4 & 19.104 & 20.632 & \chime & \citet{Li_2026} \\
20220610A & \chg{1.016} & 1458.1 & 351.073 & $-$33.514 & \askap & \citet{Shannon_2025} \\
20220717A & \chg{0.3630} & 634.69 & 293.304 & $-$19.288 & \meerkat & \citet{Rajwade_2024} \\
20220725A & 0.1926 & 290.4 & 353.315 & $-$35.990 & \askap & \citet{Shannon_2025} \\
20220726A\chg{\tnm{i}} & 0.3619 & 686.55 & 73.946 & 69.929 & \dsa & \citet{Sharma_2024, Connor_2025} \\
20220801A & \chg{0.3675} & 413.0 & 54.963 & 70.182 & \dsa & \citet{McCarty_2026} \\
20220825A & 0.2414 & 651.24 & 311.981 & 72.585 & \dsa & \citet{Sharma_2024, Law_2024_DSA110} \\
20220831A\chg{\tnm{+}} & 0.262 & \chg{1146.25} & 338.696 & 70.538 & \dsa & \citet{Connor_2025} \\
20220912A & 0.0771 & 219.46 & 347.270 & 48.707 & \chime & \citet{Ravi_2023} \\
20220914A\chg{\tnm{i}} & 0.1139 & 631.28 & 282.057 & 73.337 & \dsa & \citet{Sharma_2024, Law_2024_DSA110} \\
20220918A & 0.491 & 656.8 & 17.592 & $-$70.811 & \askap & \citet{Shannon_2025} \\
20220920A\chg{\tnm{i}} & \chg{0.1582} & 315.00 & 240.257 & 70.919 & \dsa & \citet{Sharma_2024, Connor_2025} \\
20221012A\chg{\tnm{i}} & 0.2847 & 441.08 & 280.799 & 70.524 & \dsa & \citet{Sharma_2024, Law_2024_DSA110} \\
20221022A\chg{\tnm{*,b,d}} & 0.0149 & \chg{116.84} & 48.629 & 86.872 & \chime & \citet{Mckinven_2025} \\
20221027A\chg{\tnm{*,f,i}} & \chg{0.5422} & \chg{452.50} & 130.872 & 72.101 & \dsa & \citet{Sharma_2024, Connor_2025} \\
20221029A & \chg{0.975} & 1391.05 & 141.963 & 72.452 & \dsa & \citet{Sharma_2024, Connor_2025} \\
20221101B & 0.2395 & \chg{490.70} & 342.216 & 70.681 & \dsa & \citet{Sharma_2024, Connor_2025} \\
20221106A & 0.2044 & 343.8 & 56.705 & $-$25.570 & \askap & \citet{Shannon_2025} \\
20221113A & 0.2505 & \chg{411.40} & 71.411 & 70.307 & \dsa & \citet{Sharma_2024, Connor_2025} \\
20221116A\chg{\tnm{*,e}} & 0.2764 & \chg{640.60} & 21.210 & 72.654 & \dsa & \citet{Sharma_2024, Connor_2025} \\
20221203A & \chg{0.51} & 602.25 & 315.130 & 72.038 & \dsa & \citet{Hussaini_2025} \\
20221219A\chg{\tnm{i}} & \chg{0.553} & \chg{706.70} & 257.630 & 71.627 & \dsa & \citet{Sharma_2024, Connor_2025} \\
20230124A\chg{\tnm{i}} & 0.0939 & \chg{590.60} & 231.916 & 70.968 & \dsa & \citet{Sharma_2024, Connor_2025} \\
20230125D & 0.3265 & 640.08 & 150.205 & $-$31.545 & \meerkat & \citet{Pastor-Marazuela_2026} \\
20230203A\chg{\tnm{d}} & 0.1464 & 420.1 & 151.662 & 35.694 & \chime & \citet{Chime_2025} \\
20230216A\chg{\tnm{*,f}} & 0.531 & \chg{828.00} & 156.472 & 3.437 & \dsa & \citet{Sharma_2024, Connor_2025} \\
20230222A\chg{\tnm{*,d,e}} & 0.1223 & 706.1 & 106.960 & 11.225 & \chime & \citet{Chime_2025} \\
20230222B\chg{\tnm{d}} & \chg{0.11} & 187.8 & 238.739 & 30.899 & \chime & \citet{Chime_2025} \\
20230307A\chg{\tnm{i}} & \chg{0.2706} & \chg{608.90} & 177.781 & 71.696 & \dsa & \citet{Sharma_2024, Connor_2025} \\
20230311A\chg{\tnm{*,d,f}} & \chg{0.1918} & 364.3 & 91.110 & 55.946 & \chime & \citet{Chime_2025} \\
20230501A\chg{\tnm{i}} & \chg{0.3015} & \chg{532.50} & 340.027 & 70.922 & \dsa & \citet{Sharma_2024, Connor_2025} \\
20230506C & 0.3896 & \chg{772} & 12.100 & 42.006 & \vla & \citet{Anna-Thomas_2025} \\
20230521B\chg{\tnm{*,e,k}} & 1.354 & \chg{1342.90} & 351.036 & 71.138 & \dsa & \citet{Connor_2025} \\
20230526A & \chg{0.157} & 361.4 & 22.233 & $-$52.717 & \askap & \citet{Shannon_2025} \\
20230613A & 0.3923 & 483.51 & 356.853 & $-$27.053 & \meerkat & \citet{Pastor-Marazuela_2026} \\
20230626A & 0.327 & \chg{451.20} & 235.630 & 71.134 & \dsa & \citet{Sharma_2024, Connor_2025} \\
20230628A\chg{\tnm{i}} & \chg{0.127} & 345.15 & 166.787 & 72.282 & \dsa & \citet{Sharma_2024, Connor_2025} \\
20230703A\chg{\tnm{d}} & 0.1184 & 291.3 & 184.624 & 48.730 & \chime & \citet{Chime_2025} \\
20230708A & \chg{0.105} & 411.51 & 303.116 & $-$55.356 & \askap & \citet{Shannon_2025} \\
20230712A & 0.4525 & 586.96 & 167.359 & 72.558 & \dsa & \citet{Sharma_2024, Connor_2025} \\
20230718A\chg{\tnm{*,a,j}} & 0.035 & 477.0 & 128.162 & $-$40.452 & \askap & \citet{Shannon_2025} \\
20230730A\chg{\tnm{d,k}} & 0.2115 & 312.5 & 54.665 & 33.159 & \chime & \citet{Chime_2025} \\
20230808F\chg{\tnm{*,f}} & 0.3472 & 653.2 & 53.304 & $-$51.935 & \meerkat & \citet{Hanmer_2025} \\
20230814B & 0.5535 & \chg{696.40} & 335.975 & 73.026 & \dsa & \citet{Connor_2025} \\
20230902A & 0.3619 & 440.1 & 52.140 & $-$47.334 & \askap & \citet{Shannon_2025} \\
20230907D & 0.4638 & 1030.79 & 187.143 & 8.658 & \meerkat & \citet{Pastor-Marazuela_2026} \\
20230913G & \chg{0.3024} & \chg{518.70} & 305.037 & 70.793 & \dsa & \chg{\citet{Verdi_2026}} \\
20230926A\chg{\tnm{d}} & 0.0553 & 222.8 & 269.125 & 41.814 & \chime & \citet{Chime_2025} \\
20230930A & 0.0925 & \chg{456} & 10.507 & 41.417 & \vla & \citet{Anna-Thomas_2025} \\
20231005A\chg{\tnm{d}} & 0.0713 & 189.4 & 246.028 & 35.449 & \chime & \citet{Chime_2025} \\
20231011A\chg{\tnm{d}} & 0.0783 & 186.3 & 18.241 & 41.749 & \chime & \citet{Chime_2025} \\
20231017A\chg{\tnm{d}} & \chg{0.245} & 344.2 & 346.754 & 36.653 & \chime & \citet{Chime_2025} \\
20231020B & 0.4775 & 952.2 & 57.278 & $-$37.770 & \meerkat & \citet{Pastor-Marazuela_2026} \\
20231025B\chg{\tnm{d}} & 0.3238 & 368.7 & 270.788 & 63.989 & \chime & \citet{Chime_2025} \\
20231120A\chg{\tnm{i}} & \chg{0.0368} & \chg{438.90} & 143.984 & 73.285 & \dsa & \citet{Sharma_2024, Connor_2025} \\
20231123A\chg{\tnm{d}} & 0.0729 & 302.1 & 82.623 & 4.476 & \chime & \citet{Chime_2025} \\
20231123B\chg{\tnm{i}} & \chg{0.2621} & \chg{396.70} & 242.538 & 70.785 & \dsa & \citet{Sharma_2024, Connor_2025} \\
20231128A\chg{\tnm{d}} & 0.1079 & 331.6 & 199.578 & 42.993 & \chime & \citet{Chime_2025} \\
20231201A\chg{\tnm{d}} & 0.1119 & 169.4 & 54.589 & 26.818 & \chime & \citet{Chime_2025} \\
20231204A\chg{\tnm{d}} & 0.0644 & 221.0 & 207.999 & 48.116 & \chime & \citet{Chime_2025} \\
20231206A\chg{\tnm{d}} & 0.0659 & 457.7 & 112.443 & 56.256 & \chime & \citet{Chime_2025} \\
20231220A & 0.3355 & \chg{491.20} & 123.909 & 73.660 & \dsa & \citet{Connor_2025} \\
20231223C\chg{\tnm{d}} & 0.1059 & 165.8 & 259.545 & 29.498 & \chime & \citet{Chime_2025} \\
20231226A & 0.1569 & 329.9 & 155.364 & 6.110 & \askap & \citet{Shannon_2025} \\
20231229A\chg{\tnm{*,b,d}} & \chg{0.019} & 198.5 & 26.468 & 35.113 & \chime & \citet{Chime_2025} \\
20231230A\chg{\tnm{d}} & 0.0298 & 131.4 & 72.798 & 2.394 & \chime & \citet{Chime_2025} \\
20231230D & 0.506 & 676.5 & 118.761 & 8.514 & \askap & \citet{Gordon_2025, Shannon_2026} \\
20240104A & 1.33 & \chg{1351.00} & 348.874 & 72.821 & \dsa & \chg{\citet{Verdi_2026}} \\
20240114A & 0.1306 & 527.65 & 321.916 & 4.329 & \chime & \citet{Tian_2024, Chen_2025} \\
20240117B & 0.643 & \chg{881} & 53.878 & $-$15.852 & \askap & \citet{Gordon_2025, Shannon_2026} \\
20240119A & \chg{0.376} & \chg{483.10} & 224.467 & 71.612 & \dsa & \citet{Connor_2025} \\
20240123A & 0.968 & \chg{1462.00} & 68.263 & 71.945 & \dsa & \citet{Connor_2025} \\
20240201A & \chg{0.0427} & 374.5 & 149.906 & 14.088 & \askap & \citet{Shannon_2025} \\
20240203C & \chg{0.2426} & \chg{454} & 8.898 & 15.841 & \askap & \citet{Gordon_2025, Shannon_2026} \\
20240203D & \chg{0.074} & \chg{272.60} & 312.619 & 73.900 & \dsa & \chg{\citet{Verdi_2026}} \\
20240209A & 0.1384 & \chg{176.52} & 289.888 & 86.064 & \chime & \citet{Eftekhari_2025, Shah_2025} \\
20240210A & \chg{0.0237} & 283.73 & 8.780 & $-$28.271 & \askap & \citet{Shannon_2025} \\
20240213A & 0.1185 & \chg{357.40} & 166.168 & 74.075 & \dsa & \citet{Connor_2025} \\
20240215A & \chg{0.21} & \chg{549.50} & 268.441 & 70.232 & \dsa & \citet{Connor_2025} \\
20240224A & \chg{0.3726} & 881.20 & 70.115 & 73.513 & \dsa & \chg{\citet{Verdi_2026}} \\
20240229A & \chg{0.287} & 491.15 & 169.984 & 70.676 & \dsa & \citet{Connor_2025} \\
20240304A & 0.2423 & 652.6 & 136.331 & $-$16.167 & \askap & \citet{Shannon_2025} \\
20240304B & \chg{2.148} & \chg{2458.20} & 182.997 & 11.813 & \meerkat & \citet{Caleb_2025} \\
20240310A & \chg{0.127} & 601.8 & 17.622 & $-$44.439 & \askap & \citet{Shannon_2025} \\
20240312D & \chg{0.0495} & \chg{330} & 51.623 & $-$54.601 & \askap & \citet{Gordon_2025, Shannon_2026} \\
20240318A & 0.112 & 256.4 & 150.393 & 37.616 & \askap & \citet{Gordon_2025, Shannon_2025} \\
20240525A & \chg{0.3266} & 491.6 & 6.783 & $-$6.890 & \askap & \citet{Gordon_2025, Shannon_2026_b} \\
20240615B & 0.073 & 200.96 & 33.964 & \chg{$-$14.624} & \askap & \citet{Gordon_2025, Shannon_2026} \\
20241027B & 0.336 & \chg{320} & 36.029 & $-$20.704 & \askap & \citet{Gordon_2025, Shannon_2026} \\
20241228A\chg{\tnm{d}} & 0.1614 & 246.53 & 216.386 & 12.025 & \chime & \citet{Curtin_2026} \\
\chg{20250206A\tnm{l}} & \chg{0.118} & \chg{207.12} & \chg{338.671} & \chg{12.179} & \chg{\chime} & \chg{\citet{Dong_2026}} \\
20250213C & \chg{0.0796} & 173.3 & 106.615 & 70.196 & \dsa & \citet{McCarty_2026} \\
\chg{20250227A} & \chg{0.0314} & \chg{156.60} & \chg{113.378} & \chg{15.223} & \chg{\chime} & \chg{\citet{Dong_2026, Simha_2026}} \\
20250303A\chg{\tnm{*,e}} & 0.3058 & 489.5 & 104.796 & 13.284 & \dsa & \citet{McCarty_2026} \\
20250316A\chg{\tnm{*,b}} & 0.0065 & 161.82 & 182.435 & 58.849 & \chime & \citet{Chime_2025_b} \\
\chg{20250410E\tnm{l}} & \chg{0.498} & \chg{619.08} & \chg{14.042} & \chg{$-$5.139} & \chg{\chime} & \chg{\citet{Dong_2026}} \\
\chg{20250507A\tnm{l}} & \chg{0.1204} & \chg{212.64} & \chg{359.633} & \chg{42.942} & \chg{\chime} & \chg{\citet{Dong_2026}} \\
\chg{20250515A\tnm{l}} & \chg{0.0625} & \chg{169.37} & \chg{42.871} & \chg{8.036} & \chg{\chime} & \chg{\citet{Dong_2026}} \\
20250518\chg{\tnm{m}} & \chg{0.6392} & 921.2 & 207.992 & 71.282 & \dsa & \citet{McCarty_2026} \\
\chg{20250607A} & \chg{0.2106} & \chg{335.87} & \chg{38.181} & \chg{$-$39.341} & \chg{\askap} & \chg{\citet{Balzan_2026}} \\
\chg{20250613A} & \chg{0.0987} & \chg{174.60} & \chg{69.138} & \chg{$-$44.533} & \chg{\askap} & \chg{\citet{Dial_2026}} \\
\chg{20250704A\tnm{l}} & \chg{0.113} & \chg{356.45} & \chg{108.450} & \chg{24.960} & \chg{\chime} & \chg{\citet{Dong_2026}} \\
20251117A & \chg{0.2719} & 473.9 & 17.022 & 14.862 & \dsa & \citet{McCarty_2026} \\
\chg{20251125A} & \chg{0.327} & 610.5 & 213.558 & 15.322 & \dsa & \citet{McCarty_2026} \\
\chg{20251130A} & \chg{0.4191} & \chg{977} & \chg{158.473} & \chg{$-$27.892} & \chg{\meerkat} & \chg{\citet{Tian_2025, Gordon_2026}} \\
20251225B & \chg{0.2188} & 300.3 & 207.095 & 17.508 & \dsa & \citet{McCarty_2026} \\
20260407E & \chg{0.4878} & 494.1 & 252.668 & 14.533 & \dsa & \citet{McCarty_2026} \\

\end{longtable}
\vspace{-0.5\baselineskip}
\noindent{\footnotesize \textbf{Notes.}\\
\chg{$^{\rm *}$Excluded from the analysis. Reasons: Galactic latitude cut (notes a and e), redshift cut (note b), DM-based host selection (note c), insecure host association (note f), photometric redshift (note g), Milky Way dominated DM (note j).}\\
\chg{$^{\rm +}$Extreme DM values ($\gtrsim 1000$\,pc\,cm$^{-3}$) at $z<0.3$ reported.}\\
\chg{$^{\rm a}$Galactic latitude $|b|<5^\circ$.}\\
\chg{$^{\rm b}$Redshift $z<0.02$.}\\
\chg{$^{\rm c}$Host search or host selection constrained by a DM-based maximum redshift. See cited papers.}\\
\chg{$^{\rm d}$Localization uncertainty larger than approximately 10$''$ (arcminute-scale or elongated ellipse). See cited papers.}\\
\chg{$^{\rm e}$Galactic latitude $5^\circ\leq|b|<10^\circ$.}\\
\chg{$^{\rm f}$Insecure host association ($\mathrm{P}_{\mathrm{host}}<0.8$ or only a most probable host identified). See cited papers.}\\
\chg{$^{\rm g}$Photometric redshift.}\\
\chg{$^{\rm h}$}Redshift was calculated given the distance to the source of $3.6$ Mpc.\\
\chg{$^{\rm i}$The redshifts reported by \citet{Connor_2025}, and for 20220207C and 20220418A also by \citet{Law_2024_DSA110}, differ from \citet{Sharma_2024}. We use the values of \citet{Sharma_2024}.}\\
\chg{$^{\rm j}$Observed DM below the Milky Way disk plus halo DM.}\\
\chg{$^{\rm k}$Redshifts based on a single emission line.}\\
\chg{$^{\rm l}$\citet{Dong_2026} round these positions to whole seconds, so they may be off by up to approximately 7.5$''$. This effect does not change our results.}\\
\chg{$^{\rm m}$Exact redshift from private DSA communication. \citet{McCarty_2026} list $z=0.64$.}\\
}

\endgroup

\end{appendix}

\bibliography{bibliography}{}
\bibliographystyle{aasjournal}



\end{document}